\documentclass[a4paper]{scrartcl}
\usepackage{comment}
\usepackage{amsmath, mathtools, amsthm, amssymb}
\usepackage[T1]{fontenc} 
\usepackage{bm} 
\usepackage{cancel} 
\usepackage[left=2.2cm,right=2.2cm,top=1.8cm,bottom=2.7cm]{geometry} 
\usepackage{xcolor}
\usepackage{hyperref} 
\usepackage{CJKutf8} 
\usepackage[normalem]{ulem} 
\usepackage{graphicx} 
\usepackage{multirow} 
\usepackage{siunitx} 
\usepackage{authblk}
\usepackage{subcaption} 
\usepackage{tikz}\usetikzlibrary{trees} 
\usepackage[square,numbers,colon]{natbib}
\setcitestyle{authoryear,open={[},close={]}}
\numberwithin{equation}{section}
\newcommand{\inv}{^{-1}}
\newcommand{\T}{^\mathrm{T}}
\newcommand{\diff}{\,\ensuremath{\operatorname{d}\!}}
\newcommand{\Uvec}{\mathbf U(\mathbf{s,t})}
\newcommand{\Xvec}{\mathbf X_{|(\mathbf{s,t})}}
\let\thingamma\gamma
\let\thinGamma\Gamma
\renewcommand{\gamma}{\bm{\thingamma}}
\renewcommand{\Gamma}{\bm{\thinGamma}}

\newcommand{\Real}{\mathbb{R}}
\newcommand{\Exp}{\mathbb{E}\,}

\DeclareMathOperator{\Cov}{Cov}
\DeclareMathOperator{\Var}{Var}
\DeclareMathOperator{\MSE}{MSE}

\newcommand*{\indicator}{\text{\usefont{U}{bbold}{m}{n}1}} 
\newcommand*{\bbzero}{\text{\usefont{U}{bbold}{m}{n}0}} 
\newcommand{\temporal}{\mathrm{te}}
\newcommand{\spatial}{\mathrm{sp}}

\allowdisplaybreaks[4] 	

\newtheorem{theorem}{Theorem}[section]
\newtheorem{proposition}[theorem]{Proposition}
\newtheorem{lemma}[theorem]{Lemma}

\theoremstyle{definition}

\newtheorem{definition}[theorem]{Definition}
\newtheorem{assumption}[theorem]{Assumption}

\title{Optimal Sampling Designs for Spatio-Temporal Prediction}
\author{Holger Dette}
\author{Robin Solinus} 
\affil{Department of Mathematics, Ruhr University Bochum, Germany}
\date{}

\begin{document} 

\maketitle

\begin{abstract}
We develop optimal sampling designs for the prediction of spatio-temporal stochastic processes observed with measurement error.
Based on the mean squared error of the best linear predictor, we consider integrated and standardised maximin optimality criteria. 
For models with separable covariance structures and no measurement error, both criteria factorise into spatial and temporal components, which reduces the joint design problem to marginal ones. 
In this case we derive explicit optimal designs for several temporal covariance models, including Brownian motion, Ornstein--Uhlenbeck and exponential kernels. 
We further consider unknown mean and covariance parameters by introducing compound criteria which balance prediction and parameter estimation, as well as a criterion that accounts for the additional prediction uncertainty caused by using estimated parameters for the mean and covariance of the process. 
Numerical results for a non-separable covariance model and a simulation study illustrate the performance of the proposed designs relative to conventional space-filling designs.

\end{abstract}

\setcounter{tocdepth}{1}
\clearpage

\section{Introduction}

The increasing availability of data collected repeatedly at spatially distributed 
locations has led to a growing interest in statistical methods for spatio-temporal 
processes. Typical applications arise in environmental monitoring, meteorology, energy 
systems, and transportation, where observations are collected at finitely many sites 
and time points. In many such problems, the main objective is prediction of the 
underlying process over a larger spatio-temporal domain. Since the number of sensors, 
sampling locations, or observation times is often constrained by economic or practical 
considerations, the question of where and when observations should be taken becomes an 
important design problem. General accounts of spatio-temporal methodology and design 
can be found in \citet{CresWik-book-2011} and \citet{MateuMueller2012}, respectively.

Optimal sampling for prediction has a long history in spatial statistics and the 
theory of random fields \citep[see, for example,][]{N1985a, Mueller2007}. In contrast to the
classical theory of optimal design for models with independent observations, the quality of a 
design depends crucially on the underlying dependence structure. Moreover, objectives 
such as accurate prediction and precise estimation of covariance parameters may lead 
to substantially different designs \citep[see, among others,][and the references therein]{ZhuStein2005,Zimmerman2006}. Related questions arise 
for longitudinal and functional data \citep{JiMueller} and for spatially indexed 
functional data \citep{Bohorquez}.

The literature on optimal design for genuinely spatio-temporal prediction is less 
extensive. Early work includes \citet{AnguloBuesoAlonso2000}, while 
\citet{MateuMueller2012} provide a broader treatment of efficient spatio-temporal data 
acquisition and \citet{HeuvelinkEtAl2012} study sampling design for 
spatio-temporal kriging. Compared with the purely spatial setting, however, the joint 
treatment of prediction, mean and covariance parameter estimation, and the additional prediction 
uncertainty caused by estimating these parameters is still relatively underdeveloped.

In this paper, we develop optimal designs for the prediction of a square-integrable
spatio-temporal process observed with measurement error. Starting from the mean squared error of the
best linear predictor, we consider an integrated $I$-optimality criterion and a
standardised maximin criterion controlling the worst-case prediction performance over a
prescribed prediction region.

We also address the practically important case of unknown mean and covariance parameters. 
Since prediction and covariance parameter estimation may favour different sampling configurations, we introduce compound optimality criteria which balance prediction accuracy and information for parameter estimation. 
We also account for the additional prediction uncertainty induced by using
estimated covariance parameters, building on related corrections for linear and spatial models \citep[see][]{HarvilleJeske1992}.
Finally, we discuss robust extensions obtained by averaging over parameter values and covariance models. 
We illustrate our approach by (numerically) determining optimal designs for prediction based on a non-separable Gneiting covariance model \citep{Gneiting2002}, where we consider prediction
regions inside, partially outside, and completely outside the observable region. A simulation study compares the resulting designs with conventional space-filling designs when covariance parameters need to be estimated from the data.

For general non-separable covariance structures, explicit solutions are typically not
available.  However, for models with a  separable covariance structure and no measurement error, both criteria factorise into spatial and temporal components, so that products of marginally optimal designs are optimal for the
spatio-temporal problem. This reduction also
yields explicit solutions for several temporal covariance models. In particular, we
derive $I$- and maximin-optimal designs for Brownian motion, Ornstein--Uhlenbeck and exponential covariance
structures, resulting in equidistant or log-equidistant designs. These results also provide explicit solutions for the functional-data design problems considered in \citet{JiMueller}.

\section{Optimal designs for prediction from spatio-temporal data}\label{sec2}
\subsection{Modelling framework}
\noindent
We are interested in efficient designs for prediction of (parts of) the trajectory of a square-integrable spatio-temporal process
$\{ X(s,t): {(s,t)\in\Omega} \} $ with spatio-temporal domain \mbox{$\Omega\subseteq\Real^d\times [0,\infty)$}. The process is observed at $m\cdot n$~points
$\{ (s_i,t_j) \mid i=1,\, \ldots,\, m;\, j=1,\, \ldots,\, n\}$ with measurement errors, so we have observations
\begin{align} \label{eq:generalModelWithError}
U(s_i,t_j)\coloneqq X(s_i,t_j)+\varepsilon_{ij}\,,\quad i=1,\, \ldots,\,  m,\ j=1,\, \ldots,\, n\,, 
\end{align}
where the random variables $\varepsilon_{ij}$ are mutually independent and independent of the process $X$, with expected value \mbox{$\mathbb{E}[\varepsilon_{ij}]=0$} and $\Var(\varepsilon_{ij})= \sigma_{ij}^2\geq 0$. This means that at each spatial location $s_i$ we observe the process at the time points $t_1,\, \ldots,\, t_n$. 
Various special cases of the general model~\eqref{eq:generalModelWithError} have been discussed in the literature: \citet{JiMueller} consider the case $m=1$  with a single fixed spatial location $s_1$ corresponding to discretely observed functional data; for $m>1$ and fixed spatial locations, say $s_i=i$, the model corresponds to a panel functional data model \citep[see][]{KuttaJachKokoszka22024,FangGuoQiao2024,GuoLiQiaoWang2025}. If the process does not depend on the time, we obtain a spatial model, and corresponding design problems in the case of 
no measurement error (that is $\sigma_{ij}^2=0$) have been discussed by \citet{vanGroenigenSideriusStein1999}, \citet{BrusHeuvelink2007}, \citet{MuellerStehlik2009} and \citet{BaranSikolyaStehlik2013} among others.

We assume that either the spatial or the temporal locations or both can be chosen from a design space $\mathcal S \times \mathcal T\subseteq\Omega$
and call the pair $( \mathbf s, \mathbf t)$ design, where 
the vectors $ \mathbf s$ and $ \mathbf t$ are defined by 
$$
\mathbf s = (s_1,\, \ldots,\, s_m)\T\in\mathcal{S}^m, \ \mathbf t = (t_1,\, \ldots,\, t_n)\T\in \mathcal{T}^n 
$$
and the components of $ \mathbf t$ are ordered such that $t_1\leq \ldots \leq t_n$. 
The components $ \mathbf s$ and~$ \mathbf t$ are called spatial and temporal design, respectively, 
and their entries are called design points. 
For the prediction of the process $X$ the available observations are
\begin{equation}\label{eq:data}
    \{ U (\mathbf s_i , t_j )~|~1 \leq i \leq m;\, 1 \leq j \leq n \}\,.
\end{equation}

Our first result specifies the mean squared error (MSE) of the best linear prediction of $X(s_0,t_0)$ and will be the basis for the development of optimality criteria. 
Throughout, we assume that the covariance matrix~$\Cov(\Uvec)$ is non-singular for all considered designs~$(\mathbf s,\mathbf t )$. In practice, this can be achieved by replacing duplicated observations with their average and treating them as a single observation with accordingly reduced measurement-error variance.
\begin{proposition} \label{prop1}
    The best linear predictor of $X(s_0,t_0)$ 
    from the data~\eqref{eq:data}
    is 
    \begin{equation}\label{eq:predictorXs0t0}
    \widehat X(s_0,t_0)_{|(\mathbf s, \mathbf t)} = \Exp[X(s_0,t_0)] + \Cov\big(X(s_0,t_0), \Uvec\big) \Cov(\Uvec)\inv (\Uvec-\Exp[\Uvec])\,
    \end{equation} 
    and its MSE is given by
    \begin{align}
    \mathrm{MSE^*(s_0,t_0)}_{|(\mathbf{s,t})}
        \coloneqq \Exp\left(X(s_0,t_0)-\widehat{X}(s_0,t_0)_{|(\mathbf s, \mathbf t)}\right)^2
     = \label{eq:MSE_decomposition} \Var(X(s_0,t_0)) - \Var\left(\widehat{X}(s_0,t_0)_{|(\mathbf s, \mathbf t)}\right)\, \\
    =  \label{eq:PredMSEformula}
    \Var(X(s_0,t_0)) - 
        \Cov(X(s_0,t_0), \Uvec) \Cov(\Uvec)\inv \Cov(\Uvec, X(s_0,t_0))\,,
    \end{align}
    where the $mn$-dimensional observation vector $\Uvec$ is defined by $\Uvec\coloneqq (\mathbf U_{1|\mathbf{t}}\T,\, \ldots,\, \mathbf U_{m|\mathbf t}\T)\T$ and $\mathbf U_{i|\mathbf t}\coloneqq \big(U(s_i, t_1),\, \ldots,\, U(s_i, t_n)\big)\T$ denotes the vector of observations at location~$s_i$ for $i=1,\, \ldots,\, m$. 

    \noindent 
\end{proposition}

\noindent The proof of Proposition~\ref{prop1} is given in Appendix~\ref{app:proof_prop1} of the online supplement.

\subsection{Optimal designs for prediction}

In order to find an optimal design $(\mathbf s^*, \mathbf t^*)\in \mathcal{S}^m\times\mathcal{T}^n$
with good prediction properties for the process~$X$ at several locations $(s_0,t_0) \in \Omega$, we introduce two optimality criteria. The first one is a (weighted) average of the MSE over the spatio-temporal domain, and the second one is a maximin criterion that aims to minimise the worst MSE to ensure a global minimum prediction quality.

One way to minimise the MSE 
in the spatio-temporal domain is to consider the integrated mean squared error
\begin{equation}
    \label{eq:IMSE}
    \mathrm{IMSE}(\mathbf s, \mathbf t)\coloneqq\ \int
    \Exp \left(X(s_0,t_0)-\widehat{X}(s_0,t_0)_{|(\mathbf s, \mathbf t)}\right)^2 \diff \mathbb Q(s_0,t_0)\,,
\end{equation} where $\mathbb Q(s_0,t_0)$ is a finite measure with support~$\mathcal Q \eqqcolon \mathrm{supp}(\mathbb Q) \subseteq \Omega $. Here, the support defines the region of interest for prediction, and the measure itself can further weight this region.
Throughout this paper, we assume that the integral in~\eqref{eq:IMSE} with respect to the measure $\mathbb{Q}$ exists. It follows from~\eqref{eq:PredMSEformula} in Proposition~\ref{prop1} that
\begin{align*}
     \mathrm{IMSE}(\mathbf s, \mathbf t) 
    &= \int
     \Var(X(s_0,t_0)) \diff\mathbb Q (s_0,t_0) \\\
    & -\int
    \Cov(X(s_0,t_0), \Uvec) \Cov(\Uvec)\inv \Cov(\Uvec, X(s_0,t_0)) \diff \mathbb Q(s_0,t_0)~.
\end{align*}
The first integral is independent of the design and we consequently refer to a design $(\mathbf{s,t})\in\mathcal{S}^m\times\mathcal{T}^n$ as
 \emph{$I$-optimal with respect to~$\mathbb Q$} if it maximises 
\begin{equation}\label{eq:I-optimal}
 \Phi_{I} ({\mathbf{s,t}}) \coloneqq \int
 \Cov(X(s_0,t_0), \Uvec) \Cov(\Uvec)\inv \Cov(\Uvec, X(s_0,t_0)) \diff \mathbb Q(s_0,t_0)\,.
\end{equation} 
$I$-optimal designs have mainly been discussed for independent data in various models and we refer to
\citet{briendette1999} and \citet{Goos02042016} and the references therein. More recently, \citet{JiMueller} discussed designs for functional data using $I$-type optimality criteria. 
Following the last-named authors and observing~\eqref{eq:PredCov}, an $I$-optimal design maximises a \textit{scaled overall coefficient of determination} defined by 
\begin{align}\label{eq:R2integrated} 
\nonumber 
    R^2_\mathbb Q & = \frac{\int
    \Var\left(\widehat{X}(s_0,t_0)_{|(\mathbf s, \mathbf t)}\right) \diff \mathbb Q(s_0,t_0)}{\int
    \Var\left(X(s_0,t_0)\right) \diff \mathbb Q(s_0,t_0)} \\
    & = 1-\frac{\int
    \mathrm{MSE}(s_0,t_0)_{|(\mathbf{s,t})} \diff \mathbb Q(s_0,t_0)}{\int
    \Var\left(X(s_0,t_0)\right) \diff \mathbb Q(s_0,t_0)}\,,
\end{align}
where the numerator of the latter expression represents the IMSE and the denominator is assumed to be non-zero and represents the integrated variance of the process. 

Alternatively, to control the worst case prediction error one could use a maximin-optimality criterion, and we call a design $(\mathbf{s,t})\in\mathcal{S}^m\times\mathcal{T}^n$
\emph{maximin-optimal with respect to $\mathcal Q$} if it maximises 
\begin{equation}\label{eq:MaximinCriterion_long}
  \Phi_\mathrm{MM} ({\mathbf{s,t}})  \coloneqq\min_{(s_0,t_0)\in\mathcal Q} \frac{\Cov(X(s_0,t_0), \Uvec) \Cov(\Uvec)\inv \Cov(\Uvec, X(s_0,t_0))}{\Var(X(s_0,t_0))}\,.
\end{equation}
Whenever a standardised criterion is considered, we assume that the variance of the process is non-zero throughout the prediction region~$\mathcal Q$.
Note that we use a standardisation in this criterion: the variance of $X(s_0, t_0)$ is an upper bound for the numerator, as follows from~\eqref{eq:MSE_decomposition}. This approach is similar in spirit to the consideration of standardised maximin-optimal designs for regression models with independent observations \citep[as considered, for example, by][]{dette1995,CHEN2017,MASOUDI2017}. 
Recently, \citet{DasguptaMukhopadhyayKeith2024} discussed 
optimal designs minimizing the supremum of the mean squared prediction error for kriging models without a standardisation.

In the following discussion, we denote the two design-dependent expressions appearing in these definitions as 
\begin{align}
    \label{def:Gamma}
 \Gamma_{|\mathbf{(s,t)}} &\coloneqq\Cov(\Uvec)\quad\text{and}\\
\gamma_{|\mathbf{(s,t)}}(s_0,t_0) &\coloneqq\Cov\big(\Uvec , X(s_0,t_0)\big)=\Cov\big(\Xvec, X(s_0,t_0)\big)\,, 
\label{def:gamma}
\end{align}
such that the two criteria can be represented as  
\begin{align} \label{eq:I-optimalA} 
\Phi_{I} ({\mathbf{s,t}}) &=\int
\gamma_{|(\mathbf{s,t})}(s_0,t_0)\T \Gamma_{|(\mathbf{s,t})}\inv \, \gamma_{|(\mathbf{s,t})}(s_0,t_0)
 \diff \mathbb Q(s_0,t_0)\, , 
\\ 
\Phi_\mathrm{MM} ({\mathbf{s,t}}) & = \label{eq:MaximinCriterionA}
\min_{(s_0,t_0)\in\mathcal Q} \frac{\gamma_{|(\mathbf{s,t})}(s_0,t_0)\T \, \Gamma_{|(\mathbf{s,t})}\inv \, \gamma_{|(\mathbf{s,t})}(s_0,t_0)}{\Var(X(s_0,t_0))}\,.
\end{align}
We finally note that optimal designs for predicting $X(s_0,t_0)$ at a single point $(s_0,t_0)$ can be obtained by maximising the criteria~\eqref{eq:I-optimalA} and~\eqref{eq:MaximinCriterionA} using the Dirac measure $\mathbb Q=\delta_{\{(s_0,t_0)\}}$ at the point $(s_0,t_0)$ and the set ${\mathcal Q} =\{ (s_0,t_0) \} $, respectively.

\section{No measurement error, separable covariance structures and explicit solutions} \label{sec3}

\subsection{Separable covariance structures}
A widely used strategy for substantially reducing the dimensionality of covariance matrices and enabling computationally tractable inference for large spatio-temporal data sets is to assume separability, whereby the covariance function is expressed as the product of a purely spatial component~$C_\spatial$ and a purely temporal component~$C_\temporal$, that is
\begin{equation}\label{eq:CovStructureSeparableDef}
\forall\ (s,t),\, (s',t') \in \Omega : \quad
\Cov\big(U(s,t), U(s',t')\big)
=C_\spatial (s,s')\cdot C_\temporal (t,t') 
\end{equation}
\citep[see][]{KyrJour-review-1999,MarcGenton2007,CresWik-book-2011}. Under this structural assumption, the covariance matrix of 
$$
\Uvec\coloneqq \big(U(s_1, t_1),\, \ldots,\, U(s_1, t_n), U(s_2,t_1),\, \ldots,\, U(s_m,t_n)\big)\T
$$ 
can be represented as 
$$
\Cov(\Uvec) = \Gamma_{\spatial|\mathbf{s}} \otimes \Gamma_{\temporal|\mathbf{t}}\,,
$$
with the Kronecker matrix product~$\otimes$, where the matrices $\Gamma_{\spatial|\mathbf{s}}$ and $\Gamma_{\temporal|\mathbf{t}}$ are defined by
\begin{align*}
\Gamma_{\spatial|\mathbf{s}} \coloneqq \big(C_\spatial(s_i,s_j)\big)_{1\leq i,j\leq m} 
\quad\text{ and }\quad
\Gamma_{\temporal|\mathbf{t}}\coloneqq \big(C_\temporal(t_i,t_j)\big)_{1\leq i,j\leq n}\,.
\end{align*}
Even if the covariance function of the underlying process~$X$ is separable, the addition of independent measurement errors generally destroys separability of the covariance matrix of the observations. 

Now we define analogues of the criteria 
\eqref{eq:I-optimalA} and~\eqref{eq:MaximinCriterionA} for the spatial and the temporal component separately as 
\begin{align}
\begin{aligned}
    \label{eq:I-optimal_temp_or_spat_only} 
\Phi_{I}^\spatial ({\mathbf{s}}) &\coloneqq \int_{\mathcal Q_\spatial} \gamma_{|\mathbf{s}}({s}_0)\T\Gamma\inv_{\spatial|\mathbf{s}} \gamma_{|\mathbf{s}}(s_0)
 \diff \mathbb Q_\spatial (s_0)\,, \\ 
 \Phi_{I}^\temporal (\mathbf t) &\coloneqq \int_{\mathcal Q_\temporal} \gamma_{|\mathbf{t}}(t_0)\T\Gamma\inv_{\temporal|\mathbf{t}} \gamma_{|\mathbf{t}}(t_0)
 \diff \mathbb Q_\temporal (t_0)\, ,
\end{aligned}
\\
 \begin{aligned}
 \label{eq:MaximinCriterion_temp_or_spat_only}
\Phi_\mathrm{MM}^\spatial ({\mathbf{s}}) & \coloneqq 
\min_{s_0\in\mathcal Q_\spatial} \frac{\gamma_{|\mathbf{s}}({s}_0)\T\Gamma\inv_{\spatial|\mathbf{s}} \gamma_{|\mathbf{s}}(s_0)}{C_\spatial(s_0,s_0)}\, , \\
 \Phi_{\mathrm{MM}}^\temporal (\mathbf{t}) &\coloneqq\min_{t_0\in\mathcal Q_\temporal} \frac{\gamma_{|\mathbf{t}}({t}_0)\T\Gamma\inv_{\temporal|\mathbf{t}} \gamma_{|\mathbf{t}}(t_0)}{C_\temporal(t_0,t_0)}\, ,    
 \end{aligned}
\end{align}
where $\mathcal Q_\spatial \times \mathcal Q_\temporal \subseteq \Omega$ is a subset, $\mathbb Q_\spatial $ and $\mathbb Q_\temporal $ are finite measures on these respective factors of the subset, and $\gamma_{|\mathbf{s}}(s_0)\cdot\gamma_{|\mathbf{t}}(t_0) = \gamma_{|(\mathbf{s,t})}(s_0,t_0)$ is the decomposition induced by separability.
We call a design $\mathbf s \in {\mathcal S}^m$ ($\mathbf t \in {\mathcal T}^n$) marginal $I_\spatial$-optimal (marginal $I_\temporal$-optimal) if it maximises the criterion 
$\Phi_{I}^\spatial$
($\Phi_{I}^\temporal$).
The counterparts in the maximin framework, marginal $\text{MM}_\spatial$- and $\text{MM}_\temporal$-optimal designs, are defined in the same way, using the criteria in~\eqref{eq:MaximinCriterion_temp_or_spat_only}.

\begin{proposition}\label{prop:separable_kernels}
Assume that the covariance kernel is separable in the sense of~\eqref{eq:CovStructureSeparableDef} and that the observations in~\eqref{eq:generalModelWithError} have no measurement error (that is $\sigma_{i,j}^2=0$). Let $\mathbf s^*$ and $\mathbf t^*$ be marginal $I_\spatial$- and $I_\temporal$-optimal designs with respect to $\mathbb Q_\spatial$ and $\mathbb Q_\temporal$, respectively. Then the design $(\mathbf s^*,\mathbf t^*)$ is
$I$-optimal with respect to the measure~$\mathbb Q = \mathbb Q_\spatial \otimes \mathbb Q_\temporal$.

Similarly, if the covariance kernel is separable and 
$\mathbf s^*$ and $\mathbf t^*$ are marginal $\mathrm{MM}_\spatial$- and $\mathrm{MM}_\temporal$-optimal 
with respect to $\mathcal Q_\spatial$ and $\mathcal Q_\temporal$, 
the design $(\mathbf s^*,\mathbf t^*)$ is maximin-optimal 
with respect to the set
~$\mathcal Q = \mathcal Q_\spatial \times \mathcal Q_\temporal$.
\end{proposition}

\begin{proof}
  We reformulate the integrand (or numerator) of the criterion using that the Kronecker product commutes with transposition and inversion and furthermore has the property \[(A \otimes B)(C \otimes D) = AC \otimes BD,\] which holds if the matrix products $AC$ and~$BD$ are defined:
  \begin{align*}
  \gamma_{|(\mathbf{s,t})}\T(s_0,t_0) \Gamma_{|(\mathbf{s,t})}\inv \gamma_{|(\mathbf{s,t})}(s_0,t_0) 
  &= \big[\gamma_{|\mathbf{s}}(s_0)\T\otimes\gamma_{|\mathbf{t}}(t_0)\T\big]
  \big[\Gamma_{\spatial|\mathbf{s}}\inv \otimes \Gamma_{\temporal|\mathbf{t}}\inv \big] 
  \big[\gamma_{|\mathbf{s}}(s_0)\otimes\gamma_{|\mathbf{t}}(t_0)\big]\\
  &=\big[\gamma_{|\mathbf{s}}(s_0)\T \, \Gamma_{\spatial|\mathbf{s}}\inv \, \gamma_{|\mathbf{s}}(s_0)\big] \otimes
  \big[\gamma_{|\mathbf{t}}(t_0) \, \Gamma_{\temporal|\mathbf{t}}\inv \, \gamma_{|\mathbf{t}}(t_0)\big]
\end{align*}
The Kronecker product in the last term reduces to an ordinary product of the scalar integrands or numerators from the component-wise criteria from~\eqref{eq:I-optimal_temp_or_spat_only} and~\eqref{eq:MaximinCriterion_temp_or_spat_only}. 
Provided that all integrals exist and using $\mathbb Q= \mathbb Q_\spatial \otimes\mathbb Q_\temporal $, Fubini's theorem then allows to write 
$$ \Phi_{I}^\spatial(\mathbf s) \cdot \Phi_{I}^\temporal (\mathbf t) = \Phi_{I} ({\mathbf{s,t}})\,. $$
Furthermore, it shows that 
\begin{align*}
\Phi_\mathrm{MM}^\spatial ({\mathbf{s}}) \cdot \Phi_{\mathrm{MM}}^\temporal (\mathbf{t}) 
&= \min_{s_0\in\mathcal Q_\spatial} \frac{\gamma_{|\mathbf{s}}({s}_0)\T\Gamma\inv_{\spatial|\mathbf{s}} \gamma_{|\mathbf{s}}(s_0)}{C_\spatial(s_0,s_0)}\ \cdot
\min_{t_0\in\mathcal Q_\temporal} \frac{\gamma_{|\mathbf{t}}({t}_0)\T\Gamma\inv_{\temporal|\mathbf{t}} \gamma_{|\mathbf{t}}(t_0)}{C_\temporal(t_0,t_0)}\\ 
&= \min_{(s_0,t_0)\in\mathcal Q_\spatial\times \mathcal Q_\temporal} \frac{\gamma_{|\mathbf{s}}({s}_0)\T\Gamma\inv_{\spatial|\mathbf{s}} \gamma_{|\mathbf{s}}(s_0)}{C_\spatial(s_0,s_0)}\ \cdot
\frac{\gamma_{|\mathbf{t}}({t}_0)\T\Gamma\inv_{\temporal|\mathbf{t}} \gamma_{|\mathbf{t}}(t_0)}{C_\temporal(t_0,t_0)}  = \Phi_\mathrm{MM} ({\mathbf{s,t}}) 
\end{align*} 
holds for $\mathcal{Q} = \mathcal Q_\spatial \times \mathcal Q_\temporal$.
In both cases, the Cartesian product of the individual factors' maximisers is the maximiser of the joint criterion because we maximise over disjoint components of the Cartesian product design space, which proves the statement. 
\end{proof}

\subsection{Explicit solutions for marginal optimal designs}

In general, $I$- and maximin-optimal designs for prediction in spatio-temporal data analysis have to be found numerically, and we give some examples in the following section. However, under the assumption of no noise ($\sigma_{i,j}^2=0$ in~\eqref{eq:generalModelWithError}) we can determine marginal optimal designs for the temporal component explicitly for some covariance structures, if the prediction space coincides with the design space. We emphasise that these results also provide some explicit solutions to the design problems discussed in \citet{JiMueller} for functional data with specific covariance structures.
Throughout this subsection, we make the following assumption:
\begin{assumption} \label{ass1}
The observations in~\eqref{eq:generalModelWithError} have no measurement error (that is $\sigma_{i,j}^2=0$)
and the prediction space~$\mathcal Q_\temporal$ is a proper, non-negative interval and coincides with the design space~$\mathcal T$, that is $\mathcal Q_\temporal = \mathcal T = [t_\mathrm{min}, t_\mathrm{max}]$ with $0\leq t_\mathrm{min}< t_\mathrm{max}$\,.
\end{assumption}

\subsubsection{Marginal \(I_\temporal\)-optimal designs}
We begin with an auxiliary result for triangular kernels
defined by 
\begin{align}
    \label{eq:Triangular_kernel_temporal} C_\temporal(t,t') = u(t)v(t')~,~\text{for all } t,\,t' \in \mathcal T = [t_\mathrm{min},\, t_\mathrm{max}] \text{ with } t\leq t' 
\end{align}
where $u,v : \mathcal T \to \mathbb R$ are continuous, and assume that $C_\temporal$ corresponds to a non-degenerate process $\{Y_t \mid t \in \mathcal T \}$.
In this case, it follows that the function $q: \mathcal T \xrightarrow{} \Real,\ t \mapsto q(t) = u(t) /v(t) $ is 
positive, strictly increasing and continuous 
 \citep[see][]{MehrMacFadden1965}. 
Consequently, the functions $u$ and $v$ must have the same sign, and we can assume they are positive on~$\mathcal T$ without loss of generality. 
In fact, most covariance kernels considered in the literature belong to this class \citep[see, for example,][]{N1985a, zhidetpep2010, Harman}.

The following result is fundamental for the explicit calculation of optimal designs and will be proved in Appendix~\ref{app:proof_single-pair-I-optimal} of the online supplement:
\begin{proposition}
\label{prop:single-pair-I-optimal}
Let Assumption~\ref{ass1} be satisfied and assume that the covariance kernel $C_\temporal $ is of the form~\eqref{eq:Triangular_kernel_temporal}. Let the design points satisfy $t_1 < t_2 < \ldots < t_{n-1} < t_n$ such that $\Gamma_{\temporal|\mathbf t}$ is non-singular, then 
\begin{align}
\label{eq:gammmaGammainvgammaTriangularGeneral}
\gamma_{|\mathbf{t}}^\mathrm T(t) \, \Gamma_{\temporal|\mathbf t}\inv \, \gamma_{|\mathbf{t}}(t) = \begin{cases}
    \frac{u(t)^2}{q(t_1)}\,, & t< t_1\,,\\
     v(t)^2\frac{\big(q(t_{k+1})-q(t)\big)q(t_k) + \big(q(t)-q(t_k)\big)q(t)}{(q(t_{k+1})-q(t_k))} 
        \,, & t_k\leq t<t_{k+1}\,, \\
    u(t_n)v(t)\cdot\frac{v(t)}{v(t_n)}= q(t_n)v(t)^2\,, & t_n\leq t\,.
\end{cases}
\end{align}
Moreover, the marginal $I$-optimality criterion $\Phi_{I}^\temporal ({\mathbf{t}})$ in~\eqref{eq:I-optimal_temp_or_spat_only} with respect to the Lebesgue measure for the temporal component is given by
\begin{align}\label{eq:IntgammaGammagamma-general}
 \Phi_{I}^\temporal ({\mathbf{t}})
 &= \frac{1}{q(t_1)}\int_{t_\mathrm{min}}^{t_1} u(t)^2 \diff t + q(t_n)\int_{t_n}^{t_\mathrm{max}} v(t)^2 \diff t \nonumber\\
 & \quad + 
    \sum_{k=1}^{n-1} \int_{t_k}^{t_{k+1}} v(t)^2 \frac{\big(q(t_{k+1})-q(t)\big)q(t_k) + \big(q(t)-q(t_k)\big)q(t)}{q(t_{k+1})-q(t_k)} \diff t \,.
\end{align}
\end{proposition}

\noindent 
This proposition is central to deriving marginal temporal $I$-optimal designs for several triangular kernels. We start with a Brownian motion covariance kernel $C_\temporal (t,t') =t \land t'$, which is obtained from~\eqref{eq:Triangular_kernel_temporal} for $u(t)=t$ and $v(t)=1$\,.
\begin{theorem} \label{thm:BB-I-optimal-time-design}
Let Assumption~\ref{ass1} be satisfied and assume that the temporal covariance is given by 
$C_\temporal (t,t') =t \land t'$. Then, for any $n \geq 2$, the marginal {$I_\temporal$-optimal} design $\mathbf{t^*}\in \mathcal T^n = [t_\mathrm{min}, t_\mathrm{max}]^n$ with respect to the Lebesgue measure is unique and given by 
     $$ 
     \mathbf{t^*}=\big (t_1,\ t_1+\Delta,\ t_1+2\Delta,\, \ldots,\, t_1+(n-1)\Delta \big )\T\,, $$
     where the pair $(t_1,\Delta)$ is the unique solution of the two equations
     \begin{gather*}
    0=\left(n+\tfrac{1}{3}\right)t_1^3 -t_\mathrm{max}t_1^2- \left(n-\tfrac{2}{3}\right)t_\mathrm{min}^3\\
    0 = \left( t_\mathrm{max}-\left(n-\tfrac{2}{3}\right)\Delta\right)^2 \left( t_\mathrm{max}-\left(n+\tfrac{1}{3}\right)\Delta\right) - {t_\mathrm{min}^3}\,.
\end{gather*}


\noindent If $t_\mathrm{min}=0$, the design simplifies to
\begin{equation}
    \mathbf{t}^\mathbf{*} = \bigg ( 
    \frac{t_\mathrm{max}}{n+\frac{1}{3}},\  
    \frac{2t_\mathrm{max}}{n+\frac{1}{3}},\  
    \ldots,\  
    \frac{n t_\mathrm{max}}{n+\frac{1}{3}} 
    \bigg ) \,.
\end{equation}
\end{theorem}
\begin{proof}
We use the preceding Proposition~\ref{prop:single-pair-I-optimal} with $u(t)=t$ and $v(t)\equiv 1$. Elementary calculus then gives
\begin{align}\label{eq:integrationBB}
    \Phi_{I}^\temporal (\mathbf t) &=\int_{t_\mathrm{min}}^{t_\mathrm{max}} \gamma_{|\mathbf{t}}\T(t)\Gamma_{\temporal|\mathbf{t}}\inv\gamma_{|\mathbf{t}}(t) \diff t =  \frac{1}{3}\left(3t_\mathrm{max} t_n -\frac{t_\mathrm{min}^3}{t_1} - 2t_n^2 +\sum_{k=1}^{n-1} t_k(t_{k+1}-t_k)\right)
\end{align}
given a vector~$\mathbf t\in\mathcal T^n$ of ordered positive observation times.
This integral is maximised by setting the derivatives in $t_1,\, \ldots,\, t_n$ to zero,
\begin{equation}\label{eq:derivativesBB}
    \begin{aligned}
        0 & =\frac{\partial}{\partial t_k} \int_{t_\mathrm{min}}^{t_\mathrm{max}} \gamma_{|\mathbf{t}}\T(t)\Gamma_{\temporal|\mathbf{t}}\inv\gamma_{|\mathbf{t}}(t) \diff t  = \begin{cases}
            \tfrac{1}{3}\big[(t_{2}-t_1) - (t_1 - 0) + t_\mathrm{min}^3/t_1^2\big]\,, & k=1\,,\\
            \tfrac{1}{3}\big[(t_{k+1}-t_k) - (t_k - t_{k-1}) \big]\,, & k=2,\, \ldots,\, n-1\,,\\
            (t_\mathrm{max} - t_n) - \tfrac{1}{3}(t_n-t_{n-1})\,, & k=n\,,
        \end{cases}
    \end{aligned}
\end{equation}
which leads to the optimal design 
\begin{align} \label{eq:opti_design_equidistant} 
    \mathbf{t^*}=\left(t_1,\ t_1+\Delta,\ t_1+2\Delta,\ \ldots ,\ t_1+(n-1)\Delta\right)\T\,,
\end{align}
where $t_1>0$ and $\Delta>0$ are uniquely specified by the conditions 
\begin{gather*}
    t_\mathrm{max}=t_1+(n-1+\tfrac{1}{3})\Delta\,,\\
    \Delta = t_1 - \frac{t_\mathrm{min}^3}{t_1^2}\,.
\end{gather*}

\noindent The simplification for $t_\mathrm{min}=0$ and the conditions stated in the theorem follow readily.
Finally, to prove that the solution is unique, we calculate the Hessian of~$\Phi_{I}^\temporal$ in \eqref{eq:integrationBB} and obtain for any $\mathbf x = (x_1,\, \ldots,\, x_n)\T \in\Real^n$
$$
\mathbf x\T\, \nabla^2 \Phi_{I}^\temporal (\mathbf t) \,\mathbf x = 
-\frac{1}{3} \left[ 
\sum_{k=1}^{n-1}(x_{k+1}-x_k)^2 
+ x_1^2
+ 3x_n^2
+ 2\frac{t_{\min}^3}{t_1^3}x_1^2 
\right] <0\,.
$$
This shows that the function is strictly concave and proves that the design \eqref{eq:opti_design_equidistant} is the unique maximiser of the $\Phi_{I}^\temporal$.
\end{proof}

Another explicit solution can be found for the exponential covariance kernel
$C_\temporal (t,t') = e^{-\beta|t-t'|}$, which also has the form of~\eqref{eq:Triangular_kernel_temporal} for $u(t)=e^{\beta t} $ and $v(t)=e^{-\beta t}$. This kernel corresponds to a Mat\'ern kernel of order~$\nu=1/2$.

\begin{theorem}\label{thm:MaternKernel-I-optimal}
Let Assumption~\ref{ass1} be satisfied and assume that the temporal covariance is given by 
$C_\temporal (t,t') =\eta^2e^{-\beta|t-t'|} $ with parameters $\beta, \eta^2>0$\,. 
Then, for any~$n\geq2$, the marginal {$I_\temporal$-optimal} design \mbox{$\mathbf{t^*}\in [t_\mathrm{min}, t_\mathrm{max}]^n$} with respect to the Lebesgue measure is unique and given by 
\begin{equation}\label{eq:EquidistOptimalDesignExponentialCovIOptimal}
\mathbf t^*= \big ( t_\mathrm{min}+T,\ t_\mathrm{min}+T+\Delta,\ t_\mathrm{min}+T+2\Delta,\ \ldots ,\ t_\mathrm{max}-T \big )
\end{equation} 
where the pair $(T,\Delta)$ is the unique solution of the two equations
\begin{gather}
    t_\mathrm{max}-t_\mathrm{min}=(n-1)\Delta-\frac{1}{\beta}\log\left(2\frac{(2\beta \Delta -1)e^{2\beta\Delta}+1}{(e^{2\beta\Delta} - 1)^2}\right)\\
    T=\frac{(t_\mathrm{max}-t_\mathrm{min})-(n-1)\Delta}{2}\,.\label{eq:I-optimal-Matern-condition-2}
\end{gather}
\end{theorem}
\noindent
Note that~$T$ can also be expressed in terms of $t_\mathrm{min}$, $t_\mathrm{max}$ and~$\Delta$ using~\eqref{eq:I-optimal-Matern-condition-2}, which leads to the formulation
\begin{equation*}
\mathbf t^*= \big ( 
t_\mathrm{med}-\tfrac{n-1}{2}\Delta,\ 
t_\mathrm{med}-\tfrac{n-3}{2}\Delta,\ 
\ldots,\ 
t_\mathrm{med}-\tfrac{1}{2}\Delta,\ 
t_\mathrm{med}+\tfrac{1}{2}\Delta,\ 
\ldots,\ 
t_\mathrm{med}+\tfrac{n-1}{2}\Delta 
\big )\T
\end{equation*} 
with $t_\mathrm{med}=\frac{t_\mathrm{min}+t_\mathrm{max}}{2}$.
\begin{proof}[Proof of Theorem \ref{thm:MaternKernel-I-optimal}]
 First, we note that the parameter $\beta>0$ effectively rescales the time, so we can always set $\beta=1$ and use the transformed time $\tilde{t}\coloneqq \beta t \in [\beta t_\mathrm{min}, \beta t_\mathrm{max}]$. 
    Also, the constant factor~$\eta^2$ does not affect the design problem for both the $I$-optimal and the maximin criterion, because
    it scales~$\Phi_I$~\eqref{eq:I-optimal_temp_or_spat_only} by said constant and $\Phi_{\mathrm{MM}}$~\eqref{eq:MaximinCriterion_temp_or_spat_only} is not affected at all by it. Therefore, we set $\beta=1=\eta^2$ in this proof.
    We have  $u(t)=e^{ t}$ and $v(t')=e^{- t'}$, which results in $q(t)=e^{2 t}$. From~\eqref{eq:IntgammaGammagamma-general} we get by a straightforward calculation
\begin{equation}\label{eq:IntgammaGammagamma-exponential}
    \Phi_{I}^\temporal (\mathbf t)
    = n - \frac{1}{2 }e^{-2 (t_1-t_\mathrm{min})} 
    - \frac{1}{2 }e^{-2 (t_\mathrm{max}-t_n)} 
    - 2\sum_{k=1}^{n-1} (t_{k+1}-t_k)\frac{ e^{2 t_k}}{e^{2 t_{k+1}}-e^{2 t_k}} \,.
\end{equation}
    The derivatives with respect to the~$t_k$ are given by
    \begin{align*}
        \frac{\partial}{\partial t_k} \Phi_{I}^\temporal (\mathbf t)
          &= e^{-2 (t_1-t_\mathrm{min})}\indicator_{\{k=1\}} - \left(\frac{4 (t_{k+1}-t_k) e^{2 t_{k+1}}e^{2 t_{k}}}{(e^{2 t_{k+1}} - e^{2 t_{k}})^2} - \frac{2e^{2 t_{k}}}{e^{2 t_{k+1}} - e^{2 t_{k}}}\right)\indicator_{\{k\neq n\}}\\
          &\qquad\quad {}+ \left(\frac{4 (t_k-t_{k-1}) e^{2 t_k}e^{2 t_{k-1}}}{(e^{2 t_k} - e^{2 t_{k-1}})^2}-\frac{2e^{2 t_{k-1}}}{e^{2 t_k} - e^{2 t_{k-1}}}\right)\indicator_{\{k\neq1\}} - e^{-2(t_\mathrm{max}-t_n)}\indicator_{\{k=n\}}\,.
    \end{align*}
Summing the derivatives gives a telescopic sum and we can conclude
    \begin{equation}\label{eq:t1EqalsTmaxMinusTn}
    \sum\limits_{j=1}^n 0 =\sum\limits_{j=1}^n\frac{\partial}{\partial t_j} \Phi_{I}^\temporal (\mathbf t) = e^{-2 (t_1-t_\mathrm{min})}- e^{-2(t_\mathrm{max}-t_n)}\,,
    \end{equation}
    or equivalently
  $$
 \ t_1 - t_\mathrm{min}= t_\mathrm{max}-t_n\eqqcolon T \, .
  $$ 
In other words: the smallest and largest optimal design points have the same distance to the respective boundary of the time interval of interest. Furthermore, we get from the derivatives with respect to~$t_2,\, \ldots,\, t_{n-1}$ that
$$
\forall\ k \leq n-1:\left(\frac{4 (t_{k+1}-t_k) e^{2 t_{k+1}}e^{2 t_{k}}}{(e^{2 t_{k+1}} - e^{2 t_{k}})^2} - \frac{2e^{2 t_{k}}}{e^{2 t_{k+1}} - e^{2 t_{k}}}\right) = \mathrm{const.} = e^{-2 (t_1-t_\mathrm{min})}
$$
which translates -- writing $\Delta_k\coloneqq t_{k+1}-t_k$, hence $t_{k+1}=t_k+\Delta_k$ -- to
\begin{equation}\label{eq:DeltaKconstant}
\forall\ k \leq n-1:\left(\frac{4 \Delta_k e^{2\Delta_k}}{(e^{2\Delta_k} - 1)^2} - \frac{2}{e^{2\Delta_k} - 1}\right) = 2\frac{(2 \Delta_k -1)e^{2\Delta_k}+1}{(e^{2\Delta_k} - 1)^2} = \mathrm{const.} = e^{-2 (t_1-t_\mathrm{min})}\,,
\end{equation} 
and because $f(x)\coloneqq\frac{(2x -1)e^{2x}+1}{(e^{2x} - 1)^2}$ is strictly decreasing on~$\Real_+$ and therefore injective, the statement in~\eqref{eq:DeltaKconstant} implies 
$$\forall\ k \leq n-1:\ \Delta_k = \mathrm{const.} \eqqcolon \Delta$$
which shows the structure of the optimal design is in fact as stated.

\noindent To prove that this solution yields a maximum of~$\Phi_{I}^\temporal (\mathbf t)$, we set~$\Delta_0\coloneqq t_1 -t_\mathrm{min}$ and reformulate~\eqref{eq:IntgammaGammagamma-exponential} in terms of~$\mathbf d=(\Delta_0,\, \Delta_1,\, \ldots,\, \Delta_{n-1})\T$, which gives
\begin{equation}\label{eq:IntgammaGammagamma-exponential_in_terms_of_delta}
    \Phi_{I}^\temporal (\mathbf d) = n - \frac{1}{2}e^{-2\Delta_0} - \frac{1}{2}e^{-2 (t_\mathrm{max}-t_\mathrm{min}-\Delta_0 -\sum_{k=1}^{n-1}\Delta_k)} - 2\sum_{k=1}^{n-1} \Delta_k\frac{1}{e^{2 \Delta_k}-1}\,.
\end{equation}
The Hessian matrix with respect to~$\mathbf d$ has the form
\begin{equation}\label{eq:Hesse_of_exponential_I-optimal}
    \mathbf 1 \left(-2e^{-2 (t_\mathrm{max}-t_\mathrm{min}-\Delta_0 -\sum_{k=1}^{n-1}\Delta_k)}\right)\mathbf 1\T + \mathbf D\,,
\end{equation}
where $\mathbf D$ is a diagonal matrix with negative diagonal elements. The matrix \eqref{eq:Hesse_of_exponential_I-optimal} is negative definite because it is a sum of a negative semidefinite and a negative definite matrix, hence the function~\eqref{eq:IntgammaGammagamma-exponential_in_terms_of_delta} is concave. This property is preserved under the affine coordinate transformation performed earlier, so the solution of the necessary condition in fact maximises the criterion.

\noindent Finally, $T$ and $\Delta$ can be computed from the two conditions
\begin{gather}
    \label{eq:MaternCondition2}
    t_\mathrm{min}+T+(n-1)\Delta + T = t_\mathrm{max}\\
    T=-\frac{1}{2}\log\left(2\frac{(2 \Delta -1)e^{2\Delta}+1}{(e^{2\Delta} - 1)^2}\right) \label{eq:MaternConditionT}
\end{gather}
which can be reformulated as those given in the theorem. They yield a unique solution because~\eqref{eq:MaternConditionT} is increasing in~$\Delta$, hence there can be only one solution that fulfils the other condition~\eqref{eq:MaternCondition2}.
\end{proof}

We finish the discussion on $I$-optimality with another example showcasing a closed-form result for a triangular covariance kernel~\eqref{eq:Triangular_kernel_temporal}. The proof of Theorem~\ref{thm:OrnsteinUhlenbeck-I-optimal} is given in Appendix~\ref{app:proof_OrnsteinUhlenbeck-I-optimal} of the online supplement.

\begin{theorem}\label{thm:OrnsteinUhlenbeck-I-optimal}
Let Assumption~\ref{ass1} be satisfied with $t_{\min}=0$ and assume that the temporal covariance function is that of an Ornstein--Uhlenbeck process (with deterministic starting point), that is 
$$
C_\temporal (t,t')=\frac{\eta^2}{2\theta}\left(e^{-\theta|t-t'|} - e^{-\theta(t+t')}\right)\,,
$$ 
with parameters $\theta, \eta^2 >0$. Then, for any~$n\geq2$, the marginal {$I_\temporal$-optimal} design $\mathbf{t^*}\in [0, t_\mathrm{max}]^n$ with respect to the Lebesgue measure is unique and given by 
\begin{equation}\label{eq:EquidistOptimalDesignOUCovIOptimal}
\mathbf t^*= \big ( \Delta,\ 2\Delta,\ \ldots,\ n\Delta \big )\T
\end{equation} 
where $\Delta$ can be computed from the single implicit condition
\begin{equation}\label{eq:OU-Process_single_condition}
    t_\mathrm{max}-n\Delta=-\frac{1}{2\theta}\log\left(2\frac{(2\theta \Delta -1)e^{2\theta\Delta}+1}{(e^{2\theta\Delta} - 1)^2}\right)\,.
\end{equation}
\end{theorem}


\subsubsection{Marginal maximin (\(\mathrm{MM}_\temporal\)) optimality}
We now  present similar results for the marginal maximin-optimality criterion $\Phi_{\mathrm{MM}}^\temporal$ as defined in~\eqref{eq:MaximinCriterion_temp_or_spat_only}.

\begin{theorem}\label{thm:BBmaximin}
Let Assumption~\ref{ass1} be satisfied and consider a process with temporal covariance 
$C_\temporal (t,t') =t \land t'$ and design space $\mathcal T = [t_\mathrm{min}, t_\mathrm{max}]$ with $t_\mathrm{min}>0 $. 
Then, for any~$n\geq2$, the marginal $\mathrm{MM}_\temporal$-optimal design is unique and given by 
\begin{equation}\label{eq:BBoptimalMaximinDesign}
    \mathbf{t^*}=\left(
    c_0t_\mathrm{min},\ 
    cc_0t_\mathrm{min},\ 
    c^2c_0t_\mathrm{min},\ 
    \ldots,\ 
    c^{n-1}c_0t_\mathrm{min}
    \right)\T\,,
\end{equation}
where the constants $c_0$ and $c$ are the unique solutions of the equations
\begin{gather}\label{eq:Condition_c0_c_maximinBB}
    c_0^2(2c_0 -1)^{2(n-1)}=t_\mathrm{max}/t_\mathrm{min}= \tfrac{1}{4}c^{n-1}(1+\sqrt{c})^2 \,.
\end{gather}
\end{theorem}

\begin{proof}
To maximise $\Phi_{\mathrm{MM}}^\temporal (\mathbf{t})$ from~\eqref{eq:MaximinCriterion_temp_or_spat_only}, we need to determine the minimum of the expression 
\begin{equation}\label{eq:R2BrownianMotion}
R_{|\mathbf{t}}(t) \coloneqq \frac{\gamma_{|\mathbf{t}}(t)\T\Gamma\inv_{\temporal|\mathbf{t}} \gamma_{|\mathbf{t}}(t)}{C_\temporal(t,t)} = \begin{cases}
    \frac{t}{t_1}\,, & t_\mathrm{min}\leq t< t_1\,,\\
    \frac{(t_{k+1}/t-1)t_k + (t-t_k)}{t_{k+1}-t_k}\,, & t_k\leq t<t_{k+1},\ k=1,\, \ldots,\, n-1\,,\\
    t_n/t\,, & t_n\leq t\leq t_\mathrm{max}\,,
\end{cases}\end{equation}
where we used Proposition~\ref{prop:single-pair-I-optimal}. This function is continuous and has the piecewise derivative
\begin{align}
\frac{\partial}{\partial t}R_{|\mathbf{t}}(t)  = \begin{cases}
    \frac{1}{t_1}\,, & t_\mathrm{min}\leq t< t_1\,,\\
    \frac{1-t_k t_{k+1}/t^2}{t_{k+1}-t_k}\,, & t_k < t<t_{k+1},\ k=1,\, \ldots,\, n-1\,,\\
    -t_n/t^2\,, & t_n\leq t\leq t_\mathrm{max}\,.
\end{cases}\end{align} 
This derivative is zero for~$t=\sqrt{t_k t_{k+1}}$ (with positive second derivative) and local minima of the function $R_{|\mathbf{t}}$ are given by 
$R_{|\mathbf{t}}(\sqrt{t_kt_{k+1}})=\frac{2}{1+\sqrt{t_{k+1}/t_k}}$ as well as $R_{|\mathbf{t}}(t_\mathrm{min})= t_\mathrm{min}/t_1$ and $R_{|\mathbf{t}}(t_\mathrm{max})=t_n/t_\mathrm{max}$. 
If we consider these values as functions
\[
M_1(t_1) = \frac{t_{\min}}{t_1}\,; 
~~
M_{k+1}(t_k,t_{k+1})=\frac{2}{1+\sqrt{t_{k+1}/t_k}}\,,~ k=1,\, \ldots,\, n-1\,; 
~~
M_{n+1}(t_n) = \frac{t_n}{t_{\max}}\,,
\]
then $M_1$ is strictly decreasing in $t_1$, each $M_{k+1}$ is strictly increasing in $t_k$ and strictly decreasing in $t_{k+1}$, and $M_{n+1}$ is strictly increasing in $t_n$. By Lemma~\ref{lem:IfEqualPointItsMax} in the online supplement, the unique global maximum is attained in~$\mathbf{t}^*=(t_1,\, \ldots,\, t_n)$ if the values of the local minima are all equal. 
Therefore, if such a point exists, we have
\begin{equation}
    \forall\, k=1,\, \ldots,\, n-1:\quad \frac{t_\mathrm{min}}{t_1} = \frac{2}{1+\sqrt{t_{k+1}/t_k}} = \frac{t_n}{t_\mathrm{max}} \eqqcolon c_0\inv\,.
\end{equation}
Since $f(x)= \frac{1}{1+\sqrt{x}}$ is injective on~$\Real_+$, it follows that the quotient~$c$ of two adjacent design points is constant, or equivalently that the design is log-equidistant, that is the logarithms of the design points are equidistant. The optimal design therefore has the structure given in~\eqref{eq:BBoptimalMaximinDesign}, with values $c$ and~$c_0$ specified by
\begin{gather}\label{eq:MM-Brownian-easy-conditions}
    t_\mathrm{min}\cdot c_0\cdot c^{n-1}\cdot c_0 = t_\mathrm{max} \quad \text{ and } \quad 
    2c_0 = 1+\sqrt{c}
\end{gather}
or after separation
\begin{gather}
    c_0^2(2c_0 -1)^{2(n-1)}=t_\mathrm{max}/t_\mathrm{min}= \tfrac{1}{4}c^{n-1}(1+\sqrt{c})^2 >1\,.
\end{gather}
The expressions on the left and right side describe bijective functions on~$(1,\infty)$ in $c_0$ and~$c$, respectively, so there exist unique solutions $c,c_0>1$ and we obtain a unique optimal design.
\end{proof}

\noindent 
The preceding theorem can be readily extended to the whole class of processes with triangular covariance kernel:
\begin{lemma}\label{lem:MM-general-OD}
    Let Assumption~\ref{ass1} be satisfied, assume that the covariance kernel $C_\temporal $ is of the form~\eqref{eq:Triangular_kernel_temporal} with $q=u/v$ finite and strictly increasing, and let the design space be $\mathcal T=[t_\mathrm{min}, t_\mathrm{max}]$ with \mbox{$q(t_\mathrm{min})>0$}. Then, for any~$n\geq2$, the marginal $\mathrm{MM}_\temporal$-optimal design is unique and given by 
\begin{equation}\label{eq:GeneralOptimalMaximinDesign}
    \mathbf{t^*}=\left( q\inv\right)^{\otimes n}\big(
    c_0q(t_\mathrm{min}),\ 
    cc_0 q(t_\mathrm{min}),\ 
    c^2c_0 q(t_\mathrm{min}),\ 
    \ldots,\ 
    c^{n-1}c_0 q(t_\mathrm{min})
    \big)\T\,,
\end{equation}
where 
$$
f^{\otimes n}(x_1, x_2,\, \ldots,\, x_n) \coloneqq \big(f(x_1), f(x_2),\, \ldots,\, f(x_n)\big)\T\,
$$
denotes the vectorisation of a univariate function~$f$
and 
the constants $c_0$ and~$c$ are the unique solutions of the equations
\begin{gather}\label{eq:Condition_c0_c_maximin-general}
    c_0^2(2c_0 -1)^{2(n-1)}
    =q(t_\mathrm{max})/q(t_\mathrm{min})
    = \tfrac{1}{4}c^{n-1}(1+\sqrt{c})^2 \,.
\end{gather}
\end{lemma}
\noindent 
\begin{proof}[Proof of Lemma~\ref{lem:MM-general-OD}]
    The essence of the lemma is that the result of Theorem~\ref{thm:BBmaximin} applies to the transformed time~$q(t)$ for any process with triangular covariance kernel. We verify this following the preceding proof. First, we notice from Proposition~\ref{prop:single-pair-I-optimal} that 
    $$\frac{\gamma_{|\mathbf{t}}(t)\T\Gamma\inv_{\temporal|\mathbf{t}} \gamma_{|\mathbf{t}}(t)}{C_\temporal(t,t)}
    = \begin{cases}
    \frac{q(t)}{q(t_1)}\,, & t< t_1\,,\\
     \frac{\big(q(t_{k+1})/q(t)-1\big)q(t_k) + \big(q(t)-q(t_k)\big)}{q(t_{k+1})-q(t_k)} 
        \,, & t_k\leq t<t_{k+1}\,, \\
    \frac{q(t_n)}{q(t)}\,, & t_n\leq t\,
\end{cases}
    $$ 
    only depends on~$q(t)$ and~$q(t_1),\, \ldots,\, q(t_n),$ and is simply a composition of the function in~\eqref{eq:R2BrownianMotion} (as a multivariate function of~$t$, $t_1$,\, \ldots,\, $t_n$) and~$q^{\otimes (n+1)}$. 
    However, the minimisation is not affected by this transformation of time because $q$ is injective, so all the following results, including existence and uniqueness, hold under the condition that $t$, $t_\mathrm{min}$, $t_\mathrm{max}$ and~$t_1,\, \ldots,\, t_n$ are replaced by $q(t)$, $q(t_\mathrm{min})$, $q(t_\mathrm{max})$ and~$q(t_1),\, \ldots,\, q(t_n)$, where the condition~$q(t_\mathrm{min})>0$ becomes relevant.
    We finally end up with 
    $$
    q^{\otimes n} (\mathbf{t^*})=\left(
    c_0q(t_\mathrm{min}),\ 
    cc_0q(t_\mathrm{min}),\ 
    c^2c_0q(t_\mathrm{min}),\ 
    \ldots,\ 
    c^{n-1}c_0q(t_\mathrm{min})
    \right)\T
    $$
    with the conditions on $c$ and~$c_0$ stated in the lemma. All entries of this vector lie in the codomain of~$q$ as they are constructed to be smaller than~$q(t_\mathrm{max})$ and can therefore apply~$q\inv$ to them to obtain the stated result.
\end{proof}
While this lemma shows that there is a general solution to the processes with triangular covariance kernels~\eqref{eq:Triangular_kernel_temporal}, the resulting optimal designs can have a variety of forms and are especially not all log-equidistant, as the following theorem shows.

\begin{theorem} \label{thm:Matern-MM-optimal-time-design}
Under the assumptions of Theorem~\ref{thm:MaternKernel-I-optimal} (Mat\'ern covariance function with~$\nu=1/2$),
for any~$n\geq2$, the marginal $\mathrm{MM}_\temporal$-optimal design (with respect to $\mathcal Q_\temporal = \mathcal T)$ is unique and given by 
\begin{equation}\label{eq:Matern-MM-optimal-design}
    \{t_\mathrm{min}+T,\ 
    t_\mathrm{min}+T+\Delta,\ 
    t_\mathrm{min}+T+2\Delta,\ 
    \ldots,\ 
    t_\mathrm{max}-T \}\,,
\end{equation}

where $T$ and $\Delta$ can be uniquely determined from the conditions 
\begin{equation}\label{eq:MM-Matern-conditions}
\begin{aligned}
     T &= \frac{(t_\mathrm{max}-t_\mathrm{min})-(n-1)\Delta}{2}\\
    t_\mathrm{max}-t_\mathrm{min} &= (n-1)\Delta + \frac{1}{\beta}\log\left(\frac{e^{\beta\Delta} +1}{2}\right).
\end{aligned}
\end{equation}
\end{theorem}
\begin{proof}[Proof of Theorem \ref{thm:Matern-MM-optimal-time-design}]  
We assume without loss of generality that $\beta = 1=\eta^2$
and have $q(t)=e^{2 t}$, 
see proof of Theorem~\ref{thm:MaternKernel-I-optimal}. Lemma~\ref{lem:MM-general-OD} provides the optimal design 
\begin{align}
    \mathbf{t^*}&=\left(\frac{1}{2}\log\right)^{\otimes n}\big(
    c_0\exp(2t_\mathrm{min}),\ 
    cc_0 \exp(2t_\mathrm{min}),\ 
    c^2c_0 \exp(2t_\mathrm{min}),\ 
    \ldots,\ 
    c^{n-1}c_0 \exp(2t_\mathrm{min})
    \big)\T, \nonumber \\
    &=\Big(
    \log(\sqrt{c_0})+ t_\mathrm{min},\ 
    \log(\sqrt{c_0})+ \log(\sqrt c) + t_\mathrm{min},\ 
    \log(\sqrt{c_0})+ 2\log(\sqrt c) + t_\mathrm{min},\ 
    \ldots,\ \\
    &\qquad \qquad
    \log(\sqrt{c_0})+ (n-1)\log(\sqrt c) + t_\mathrm{min}
    \Big)\T\,.
\end{align}
We select $\Delta=\log(\sqrt c)$ and $T=\log(\sqrt{c_0})$ to match the form stated in the theorem. Now it remains to prove the conditions~\eqref{eq:MM-Matern-conditions}. Therefore, instead of the variable-separated conditions from Lemma~\ref{lem:MM-general-OD}, it is easier to use the equivalent ones in~\eqref{eq:MM-Brownian-easy-conditions} (with $t_\mathrm{min},\ t_\mathrm{max}$ replaced by $q(t_\mathrm{min}),\ q(t_\mathrm{max})$). These give 
$$ 
\exp(2t_\mathrm{min})\cdot c_0\cdot c^{n-1}\cdot c_0 = \exp(2t_\mathrm{max}) 
\qquad \text{and} \qquad
2c_0 = 1+\sqrt{c} = \exp(\Delta)+1
$$
which are equivalent to
$$
t_\mathrm{max} -t_\mathrm{min} = \log(\sqrt{c_0}) + (n-1)\log(\sqrt c) + \log(\sqrt{c_0}) 
\qquad \text{and}\qquad 
2T=\log(c_0)=\log\left(\frac{e^\Delta+1}{2}\right)
$$
and then are readily identified as equivalent to~\eqref{eq:MM-Matern-conditions}.
\end{proof}

Finally, to complete the discussion on MM-optimality, we consider the Ornstein--Uhlenbeck process again, where the optimal design can also be expressed in a closed formula:

\begin{proposition}\label{thm:OU-MM-optimal-time-design}
Let Assumption~\ref{ass1} with $t_\mathrm{min} >0 $  be satisfied and assume that the temporal covariance function is that of an Ornstein--Uhlenbeck process (with deterministic starting point) like in Theorem~\ref{thm:OrnsteinUhlenbeck-I-optimal}. 
For any~$n\geq2$, the marginal $\mathrm{MM}_\temporal$-optimal design on the interval $[t_\mathrm{min}, t_\mathrm{max}]$   is unique and given by $\mathbf t^*= \big (t_1,\, t_2,\, \ldots,\, t_n \big )\T$ with
\begin{equation}\label{eq:OU-MM-optimal-design}
t_k = \frac{1}{2\theta} \log\left( 
1+a^{2(k-1)} \tfrac{1+a}{2} (e^{2\theta t_\mathrm{min}}-1)
\right)
\end{equation} 
where $a$ can be computed from the implicit condition
\begin{equation}
    \frac{e^{2\theta t_\mathrm{max}}-1}{e^{2\theta  t_\mathrm{min}}-1}= \tfrac{1}{4}a^{2(n-1)}(1+a)^2\,.
\end{equation}
\end{proposition}
\noindent This is a direct consequence of Lemma~\ref{lem:MM-general-OD} together with~$q(t)=e^{2\theta t}-1$ and the reparametrisations $c=a^2$ and $c_0=\frac{1+a}{2}$.

In summary, although Lemma~\ref{lem:MM-general-OD} provides a general result for processes with triangular covariance kernels~\eqref{eq:Triangular_kernel_temporal}, the $\text{MM}_\temporal$-optimal designs for these processes can take diverse forms; we have obtained a log-equidistant design~\eqref{eq:BBoptimalMaximinDesign}, an equidistant one~\eqref{eq:Matern-MM-optimal-design} and a design that is neither~\eqref{eq:OU-MM-optimal-design}. Nevertheless, the optimal designs are $(\log\,\circ\, q)$-equidistant, that is $\log(q(t_k)),\ k=1,\, \ldots,\, n$ are equidistant.

\section{Estimation of the mean and covariance function} \label{sec4}

So far we have considered the optimal design problem under the assumption that the mean and covariance function of the process $\{ X(s,t): {(s,t)\in\Omega} \} $ are known so that the best linear prediction in \eqref{eq:predictorXs0t0} can be explicitly calculated from the data. As this is rarely the case in real applications, we now develop design criteria for situations where these functions have to be estimated as well.

A natural strategy would be to estimate the mean and covariance functions in a pilot study and plug these estimates into the criteria \eqref{eq:I-optimalA} and~\eqref{eq:MaximinCriterionA}. However, sufficiently accurate non-parametric estimation typically requires densely sampled data and is inherently unreliable in regions with little or no observations. We therefore adopt parametric models for the mean and covariance functions. To mitigate the resulting risk of model misspecification, Section~\ref{subsec:robust_designs} introduces more robust design criteria.

\subsection{Parametric models for the mean and covariance functions}
\label{sec41}

We assume that the mean and covariance function belong to the parametric families
\begin{equation}\label{eq:general_parametric_model}
\begin{aligned}
    \mathbb{E} [X(s,t)]  &= \mu (s,t, \alpha) \\
    \Cov \big( X(s,t), X(s',t') \big) 
    & = C(s,s',t,t', \beta)
\end{aligned}
\end{equation}
where $\mu$ is a known mean function, $C$ is a known covariance function and $\alpha\in\Real^p $ and $\beta\in\Real^q $ are (unknown) parameters. For convenience, we assume parameters governing the measurement-error variance to be part of~$\beta$.
Typical examples for covariance models have been developed in \citet{Matern1986, CressieHuang1999, Gneiting2002} among others. 
We also assume that the process and the measurement errors are Gaussian and, as before, denote the joint mean vector for the observed data in \eqref{eq:generalModelWithError} by $\bm\mu=\bm \mu(\mathbf s, \mathbf t, \alpha)$ and the covariance matrix as~$\Gamma=\Gamma(\mathbf s, \mathbf t, \beta)$. Then the log-likelihood function for the observation vector~$\mathbf u$ is, up to an additive constant, given by 
\begin{equation*}
    \ell(\textbf u, \alpha, \beta) = -\frac{1}{2} \log|\Gamma(\beta)| - \frac{1}{2} (\mathbf u-\bm\mu(\alpha))\T \Gamma\inv(\beta) (\mathbf u-\bm\mu(\alpha)) 
\end{equation*}
and the Fisher information matrix is a block diagonal matrix
$$\mathcal I = \begin{pmatrix}
    \mathcal I_\alpha & \bbzero \\
    \bbzero & \mathcal I_\beta 
\end{pmatrix}
$$
with appropriate zero matrices~$\bbzero$ and $\mathcal I_\alpha \in \Real^{p\times p}$ and $\mathcal I_\beta \in \Real^{q\times q}$ where the entries can be calculated as 
\begin{gather}
    \mathcal I_{\alpha_{i,j}} = \frac{\partial \bm\mu\T}{\partial \alpha_i} \Gamma\inv \frac{\partial \bm\mu}{\partial \alpha_j}; \qquad
    \mathcal I_{\beta_{i,j}} = \frac{1}{2} \mathrm{tr} \left(\Gamma\inv \frac{\partial \Gamma}{\partial \beta_i}\Gamma\inv \frac{\partial \Gamma}{\partial \beta_j}\right)\,.
\end{gather}

\subsection{Compound criteria for prediction and parameter estimation} \label{subsec:compound_criteria}
In the following we will use a compound criterion to address the competing goals of prediction and parameter estimation in the mean and covariance function. More specifically, let $\Phi_{\text{pred}}$ denote one of the two optimality criteria introduced in \eqref{eq:I-optimalA} and \eqref{eq:MaximinCriterionA}, and denote by $\Phi_{\text{est}}$ an information function of the Fisher information matrix~$\mathcal I$ in the sense of \citet{pukelsheim2006}.
For example,
$\Phi_A (\mathcal{I}) = \big( {\frac{1}{p+q}}\mathrm{tr}(\mathcal{I}^{-1}) \big)^{-1}$ or $\Phi_D (\mathcal{I}) = \mathrm{det}(\mathcal{I})^{1/(p+q)}$ 
could be used for~$\Phi_{\text{est}}$ and give the well-known $A$- or $D$-optimality criterion. We refer to a spatio-temporal design 
$(\mathbf s, \mathbf t)$ that maximises
\begin{equation}\label{eq:normalised_mixed_criterion}
    \Phi_{\delta} (\mathbf s, \mathbf t) \coloneqq \delta \frac{\Phi_{\text{pred}}(\mathbf s, \mathbf t)}{\max_{(\mathbf{s'}, \mathbf{t'})\in\mathcal S^m\times \mathcal T^n} \Phi_{\text{pred}}(\mathbf{s'}, \mathbf{t'})} + (1-\delta) \frac{\Phi_{\text{est}}(\mathcal I ( \mathbf s, \mathbf t))}{\max_{(\mathbf{s'}, \mathbf{t'})\in\mathcal S^m\times \mathcal T^n} \Phi_{\text{est}}(\mathcal I ( \mathbf{s'}, \mathbf{t'}))}
\end{equation}
as \textit{$\Phi_\delta$-optimal design} for prediction in the spatio-temporal model \eqref{eq:generalModelWithError}. The criterion~\eqref{eq:normalised_mixed_criterion} is non-separable, even if $\Phi_\mathrm{pred}$ and $\Phi_\mathrm{est}$ are. 
Here, $\delta \in (0,1)$ denotes a weight reflecting the relative importance of the different goals of prediction and precise parameter estimation (which is required for the explicit calculation of the prediction). Criteria of this type are called compound or multi-objective design criteria \citep[see, for example,][and the references therein]{dettekuhntschorning}. Note that in contrast to many works on optimal designs with respect to these criteria, 
the two individual criteria appearing in \eqref{eq:normalised_mixed_criterion} are normalised by the optimal values that are obtained by maximising the respective criterion separately. This normalisation transforms both criteria to the same scale~$[0,1]$ making them comparable; see \citet{dette1995} for a general discussion on standardised optimal designs. We emphasise that the criteria $\Phi_\mathrm{pred}$ and $\Phi_\mathrm{est}$ depend on the parameters~$\alpha$ and~$\beta$ as well although this is not reflected in our notation. Therefore, maximising the criterion \eqref{eq:normalised_mixed_criterion} requires prior knowledge of the parameters~$\alpha$ and~$\beta$, and~$\Phi_\delta$ is a local optimality criterion in the sense of \citet{chernoff1953}. We discuss a robust version of this criterion in Section \ref{subsec:robust_designs} and in Appendix~\ref{app:other_parameters} of the online supplement we investigate how the optimal design changes for different parameters in a selected scenario.

\subsection{Incorporating prediction uncertainty due to parameter estimation}
\label{subsec:EBULP_Criterion} 
The preceding subsection acknowledged that unknown parameters influence the optimal design and incorporated parameter estimation directly into the optimisation criterion. However, it did not specifically account for the uncertainty arising from the predictors using estimated parameters in place of the true ones and simply assumed that the estimates $\widehat\beta=\beta$, $\widehat\alpha=\alpha$ equal the true parameters.
Following the empirical kriging approach of \cite{Zimmerman2006}, we approximate the additional prediction uncertainty induced by parameter estimation using the inverse Fisher information matrix, that is  
\begin{align*}
\operatorname{MSE}(s_0,t_0,\alpha,\beta)_{|(\mathbf{s,t})}
\approx{}&
\widetilde{\operatorname{MSE}}
(s_0,t_0,\alpha,\beta)_{|(\mathbf{s,t})}
\\
&+
\operatorname{tr}\left[
\Exp\left(
\frac{\partial\widehat X(s_0,t_0, \alpha, \beta)_{|(\mathbf s, \mathbf t)}}{\partial(\alpha,\beta)}
\frac{\partial\widehat X(s_0,t_0, \alpha, \beta)_{|(\mathbf s, \mathbf t)}}{\partial(\alpha,\beta)}\T
\right)  
\mathcal I^{-1}( \mathbf s, \mathbf t,\alpha, \beta)
\right].
\end{align*}
Here, $\widetilde\MSE$ denotes the simple mean squared error which treats the parameter estimates as true known parameters and which was considered in the previous sections. $\widehat X(s_0, t_0, \alpha, \beta)_{|(\mathbf{s,t})}$ denotes the best linear unbiased predictor~\eqref{eq:predictorXs0t0} under the additional assumptions~\eqref{eq:general_parametric_model} and we neglect dependence between the derivatives of the predictor and the parameter estimation uncertainty. 
We propose to maximise the criterion 
\begin{align}
     &\Phi_{\MSE} ( \mathbf s, \mathbf t) \coloneqq \int_\mathcal Q
     \gamma_{|(\mathbf{s,t})}(s_0,t_0)\T \Gamma_{|(\mathbf{s,t})}\inv \, \gamma_{|(\mathbf{s,t})}(s_0,t_0) \nonumber\\
     &\qquad - 
     \operatorname{tr}\left[
\Exp\left(
\frac{\partial\widehat X(s_0,t_0, \alpha, \beta)_{|(\mathbf s, \mathbf t)}}{\partial(\alpha,\beta)}
\frac{\partial\widehat X(s_0,t_0, \alpha, \beta)_{|(\mathbf s, \mathbf t)}}{\partial(\alpha,\beta)}\T
\right)  
\mathcal I^{-1}( \mathbf s, \mathbf t,\alpha, \beta)
\right]\diff \mathbb Q(s_0,t_0) \label{eq:msedirect_criterion}
\\
     &= \Phi_I(\mathbf s, \mathbf t) - \operatorname{tr}\left[
\mathcal I^{-1} ( \mathbf s, \mathbf t,\alpha, \beta)
\int_\mathcal Q \Exp\left(
\frac{\partial\widehat X(s_0,t_0, \alpha, \beta)_{|(\mathbf s, \mathbf t)}}{\partial(\alpha,\beta)}
\frac{\partial\widehat X(s_0,t_0, \alpha, \beta)_{|(\mathbf s, \mathbf t)}}{\partial(\alpha,\beta)}\T
\right) \diff \mathbb Q(s_0,t_0)
\right] \nonumber
\end{align}
to determine a design for the prediction of the processes $\{ X(s,t): {(s,t)\in\Omega} \} $
in $\mathcal Q=\mathrm{supp}(\mathbb Q)$.

Corresponding integrated and maximin criteria can be defined in the same way as in Section \ref{sec2} and the details are omitted for brevity. Note that, whilst they incorporate the additional prediction uncertainty introduced by parameter estimation, these criteria are also local optimality criteria requiring prior knowledge of the parameters $(\alpha, \beta)$.

\subsection{Robust designs} 
\label{subsec:robust_designs}

As pointed out previously, the designs maximising the criteria introduced in this section depend on the chosen model for the mean and covariance function, and on the (unknown) parameters $\alpha, \beta$. Such designs can be sensitive to model and parameter misspecification, so we briefly discuss a robustified version of the criterion in this section, which is obtained by forming a weighted average of these criteria over different models and parameters. Optimality criteria of this type have been considered by numerous authors and are called model-robust and Bayesian optimality criteria; see \citet{laeuter1974} and \citet{chaver1995} for early references.

More specifically, let ${\cal M}$ denote a finite set of candidate models for the mean and covariance functions. To make the dependence of a criterion~$\Phi$ on the particular model~$M$ and its parameters explicit, we denote it by
$\Phi(\mathbf s,\mathbf t,\alpha_M,\beta_M,M)$
in the following discussion.
We assign a weight~$\pi_M\geq 0$ to each model~$M\in\mathcal M$, where $\sum_{M\in\mathcal M}\pi_M=1$.
Similarly, for each model~$M$, we select a prior distribution~$\xi_M$ with finite support on the parameter space of~$M$.
A \emph{robust $I$-$\Phi$-} or \emph{MM-$\Phi$-optimal design} for prediction in the spatio-temporal model~\eqref{eq:generalModelWithError} maximises
\begin{equation}
    \label{robust}
    \sum_{M\in\mathcal M}\pi_M
    \int \Phi(\mathbf s,\mathbf t,\alpha_M,\beta_M,M)
    \,d\xi_M(\alpha_M,\beta_M).
\end{equation}
This can be applied to any of the criteria introduced earlier. The details are omitted for brevity.

\section{Some numerical results for optimal designs}
\label{sec5}
For simple, one-dimensional cases, it is possible to calculate $\Phi_I$- and $\Phi_\mathrm{MM}$-optimal designs explicitly, see Section~\ref{sec3}. In higher dimensions and with the incorporation of parameter uncertainty in Section~\ref{sec4}, an explicit solution of the design problem becomes infeasible. We therefore resort to numerical methods to calculate and discuss some illustrative examples in this section.
More specifically, we consider a second order stationary Gaussian process with zero mean and a Gneiting-type covariance function 
\begin{align}\label{eq:gneiting}
G((s,t), (s',t')) = \left.\exp\left(-\left(\frac{\|s-s' \|^2}{(|t-t'|^{2\alpha}+1}\right)^\kappa\right) \right/ \left(|t-t'|^{2\alpha}+1\right)
\end{align}
with parameters $\alpha, \kappa \in (0,1]$ and normal measurement errors~$\varepsilon_{i,j}\sim \mathcal N (0, \sigma^2)$ in model~\eqref{eq:generalModelWithError}. Some details about this non-separable function~$G$ and the related Fisher information matrix can be found in Appendix~\ref{app:GneitingCovFunction} of the online supplement. Hence, the parametric model for the observations is given by 
\begin{equation}\label{eq:ExampleProcessObs}
    \mathbf U(\mathbf{s,t}; \mu, \alpha, \kappa, \sigma^2) \sim \mathcal{N} (\mu\mathbf{1}_{mn}  , \mathbf G(\mathbf{s, t}) + \sigma^2\mathbf{I}_{mn}) 
\end{equation}
for any pair of vectors~$(\mathbf s,\ \mathbf t)\in
\mathcal{S}^m\times \mathcal{T}^n$ of spatio-temporal coordinates, with parameters \mbox{$\mu\in\Real$} and~$\sigma^2>0$. 
Here, 
$\mathbf G(\mathbf s,\mathbf t) \coloneqq \big ( G \big ((s_i,t_j),(s_k,t_\ell) \big ) \big )_{(i,j),(k,\ell)} $ denotes the $mn\times mn$ covariance matrix induced by the covariance function $G$ in \eqref{eq:gneiting},
where the indices are ordered as in \eqref{eq:data} (the dependence on $\alpha,\kappa$ is suppressed for the sake of brevity).
The parameters are chosen as $\mu=0,$ $\alpha=\kappa=\tfrac{3}{4}$ and~$\sigma^2=0.3$ in this section.
 
The observable region is set to $\mathcal S \times \mathcal T = [0,1]^2 \times [0,1]$, while we study three different prediction regions 
\begin{equation}\label{eq:prediction_regions_Q}
   \begin{aligned}
    \mathcal Q_1 &= [0,1]\times [0,1] \times [0,1]\,,\\
    \mathcal Q_2 &= [0.5,1.5]\times [0,1] \times [0.5,1.5]\,,\\
    \mathcal Q_3 &= [1,2]\times [0,1] \times [1,2]\,,
\end{aligned} 
\end{equation}
which are completely, partially, and not observable, respectively. For the sample size we choose $m\cdot n = 9 \cdot 15 = 135$, which reflects the fact that it is often easier to observe at more time points than to observe at additional spatial locations. We use the true parameters as guesstimates for the optimisation of $\Phi_\delta$~\eqref{eq:normalised_mixed_criterion} and $\Phi_\mathrm{MSE}$~\eqref{eq:msedirect_criterion}. In~$\Phi_\delta$, we use $\Phi_\mathrm{est}=\Phi_D(\mathcal I)=\mathrm{det}(\mathcal I)^\frac{1}{p+q}$ ($p+q=4$ is the number of parameters to be estimated, including~$\sigma^2$) and $\Phi_\mathrm{pred}=\Phi_I$, where the integration is performed with respect to the uniform distribution on the different sets~$\mathcal Q$, and the integral in~$\Phi_\mathrm{MSE}$ is taken with respect to the same measures. The optimisation is performed using the conjugate gradients method from \textsf{R}'s \texttt{optim} function \citep{R_stats} and the integrals are approximated using 15625~points (cubic lattice with 25~points in each dimension). We constrain the optimisation with the help of scale transformations $\mathcal S \rightarrow \Real^2$ and $\mathcal T \rightarrow \Real$. Since the optimisation problems are generally non-convex, global optimality of the resulting designs cannot be guaranteed. We therefore refer to these designs as numerically optimised designs.

\begin{figure}
    \centering
    \begin{tabular}{p{0.29\textwidth} p{0.33\textwidth} p{0.30\textwidth}}
        $\mathcal Q_1 = [0,1]\times [0,1] \times [0,1]$ &  
        $\mathcal Q_2 = [0.5,1.5]\times [0,1] \times [0.5,1.5]$ & 
        \hspace{0mm} $\mathcal Q_3 = [1,2]\times [0,1] \times [1,2]$ 
    \end{tabular}
\begin{subfigure}{\textwidth}
    \centering
    \includegraphics[width=1.0\linewidth]{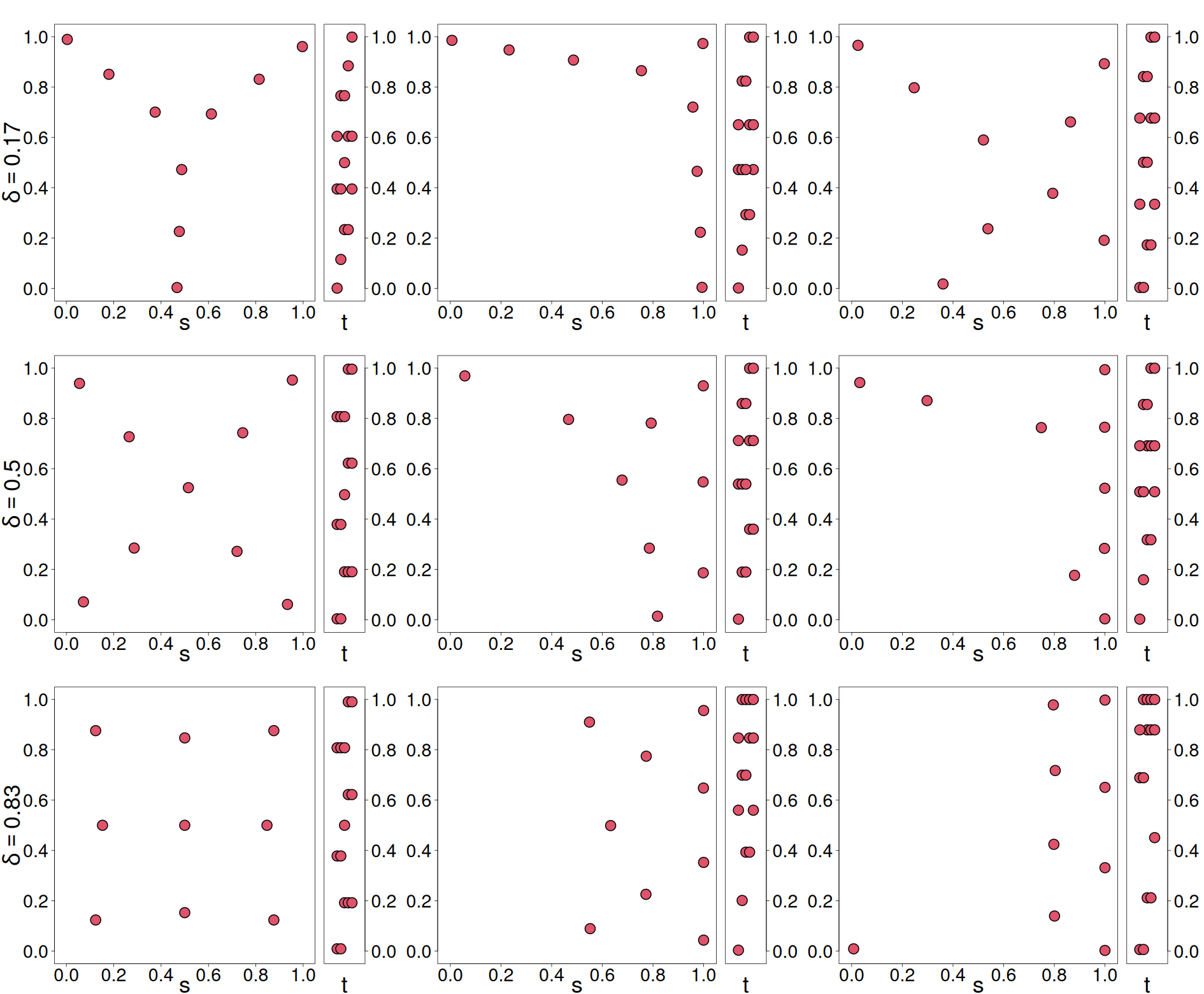}
    \caption{Compound optimised designs~\eqref{eq:normalised_mixed_criterion} for different values of~$\delta$}
    \label{fig:compound_designs}
\end{subfigure}

\begin{subfigure}{\textwidth}
    \centering
    \includegraphics[width=1.0\linewidth]{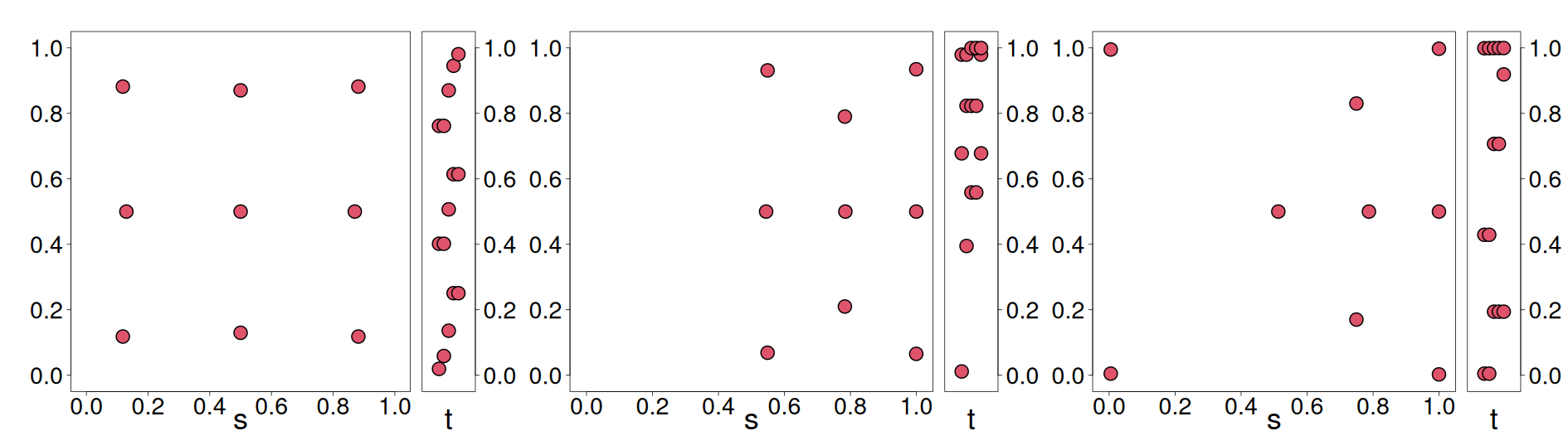}
    \caption{$\Phi_\mathrm{MSE}$-optimised designs~\eqref{eq:msedirect_criterion}}
    \label{fig:wholistic_designs}
\end{subfigure}
\caption{Numerically optimised designs on~$\mathcal S\times \mathcal T = [0,1]^2 \times [0,1]$ with $m=9$ spatial and $n=15$ temporal points. The top three rows display compound~\eqref{eq:normalised_mixed_criterion} optimised designs with different weights~$\delta$ and the bottom row displays $\Phi_\mathrm{MSE}$-optimised designs maximising the criterion~\eqref{eq:msedirect_criterion}. The underlying process's covariance function is the Gneiting-type one defined in~\eqref{eq:gneiting} with parameters $\alpha=\tfrac{3}{4}$ and $\kappa=\tfrac{3}{4}$, and the variance of the measurement error is~$0.3$ everywhere.}
\label{fig:compound_ODs_cases}
\end{figure}

The resulting numerically optimised designs for several scenarios are displayed in Figure~\ref{fig:compound_ODs_cases}. 
Each plot shows the observable spatial region~$\mathcal S$ next to a strip chart of the observable time region~$\mathcal T$; the dots on each panel indicate the optimised spatial (left) and temporal (right) locations. 
The first three rows correspond to numerically optimised designs~$(\mathbf s^*_\delta, \mathbf t^*_\delta)$, which maximise~$\Phi_\delta$ for different weights $\delta = \tfrac{1}{6}, \tfrac{1}{2}, \tfrac{5}{6}$.
The last row displays $\Phi_\mathrm{MSE}$-optimised designs~$(\mathbf s^*, \mathbf t^*)$ maximising the criterion~$\Phi_\mathrm{MSE}$.
The columns correspond to the different prediction regions~\eqref{eq:prediction_regions_Q}: 
in the first column $\mathcal Q=\mathcal Q_1=\mathcal S \times \mathcal T$ it is identical to the observable region, in the second column $\mathcal Q=\mathcal Q_2$ is shifted by a half width in the temporal and one spatial dimension, hence partially observable, and in the third column $\mathcal Q=\mathcal Q_3$ is now shifted by a full width each, yielding an entirely unobservable prediction region. 

Tables~\ref{tab:compound_crit_values} and~\ref{tab:EBLUP_crit_values} report the theoretical performance of the different designs with respect to the criteria and are interpreted as follows. Compound optimised designs are considered in Table~\ref{tab:compound_crit_values}, and Table~\ref{tab:EBLUP_crit_values} refers to the $\Phi_\mathrm{MSE}$-optimised designs.
In both tables, the criterion values of the numerically optimised designs (as depicted in Figure~\ref{fig:compound_ODs_cases}) are compared to those of an equidistant space-filling reference design $(\mathbf s_R, \mathbf t_R)$ with 
\begin{equation}\label{eq:ref_design}
    \begin{aligned}
        \mathbf s_R &=\Big(\left(\tfrac{1}{6},\tfrac{1}{6}\right), \left(\tfrac{1}{6},\tfrac{3}{6}\right), \left(\tfrac{1}{6},\tfrac{5}{6}\right), \left(\tfrac{3}{6},\tfrac{1}{6}\right), \left(\tfrac{3}{6},\tfrac{3}{6}\right), 
        \left(\tfrac{3}{6},\tfrac{5}{6}\right), \left(\tfrac{5}{6},\tfrac{1}{6}\right), \left(\tfrac{5}{6},\tfrac{3}{6}\right), \left(\tfrac{5}{6},\tfrac{5}{6}\right)\Big)\T\,, \\
        \mathbf t_R &= \left(\tfrac{1}{30},\, \tfrac{3}{30},\, \tfrac{5}{30},\, \ldots,\, \tfrac{25}{30},\, \tfrac{27}{30},\, \tfrac{29}{30}\right)\T.
    \end{aligned}
\end{equation} 

Table~\ref{tab:compound_crit_values} displays the ratio of those criterion values, which are non-negative by definition. It consists of three sections, referring to the~$\Phi_I$-, $\Phi_D$- and $\Phi_\delta$-criterion. Each section considers three different prediction regions $\mathcal Q_1$, $\mathcal Q_2$ and $\mathcal Q_3$ and three different weights in the compound optimality criterion (with the same structure as Figure~\ref{fig:compound_designs}). Ratios greater than $1$ signify superiority of the numerically optimised design, which is trivially true for the criterion~$\Phi_\delta$ which the optimised design optimises.

In contrast to Table \ref{tab:compound_crit_values}, we report the actual criterion values in Table \ref{tab:EBLUP_crit_values}. Since $\Phi_{\mathrm{MSE}}$ may also take negative values, ratios of criterion values are not particularly informative. 

\begin{table}[h]
    \centering
    \begin{tabular}{c|ccc|ccc|ccc}
                              & \multicolumn{3}{c}{$\frac{\Phi_I (\mathbf s^*_\delta, \mathbf t^*_\delta)}{\Phi_I(\mathbf s_R, \mathbf t_R)}$} & \multicolumn{3}{|c|}{$\frac{\Phi_D (\mathbf s^*_\delta, \mathbf t^*_\delta)}{\Phi_D(\mathbf s_R, \mathbf t_R)}$} & \multicolumn{3}{c}{$\frac{\Phi_\delta (\mathbf s^*_\delta, \mathbf t^*_\delta)}{\Phi_\delta(\mathbf s_R, \mathbf t_R)}$}\\
             $\delta$            & $\mathcal Q_1$ & $\mathcal Q_2$ & $\mathcal Q_3$ & $\mathcal Q_1$ & $\mathcal Q_2$ & $\mathcal Q_3$ & $\mathcal Q_1$ & $\mathcal Q_2$ & $\mathcal Q_3$ \\\hline
         1/6 & 0.93 & 1.09 & 1.29 & 1.12 & 1.13 & 1.11 & 1.08 & 1.13 & 1.13 \\
         3/6 & 0.99 & 1.13 & 1.39 & 1.11 & 1.11 & 1.11 & 1.05 & 1.12 & 1.23 \\
         5/6 & 1.00 & 1.17 & 1.44 & 1.07 & 1.07 & 1.07 & 1.01 & 1.15 & 1.36  \end{tabular} 
    \caption{Ratios of the different optimality criteria's values for the compound optimised design~$(\mathbf s^*_\delta, \mathbf t^*_\delta)$ and the reference design~$(\mathbf s_R, \mathbf t_R)$ from~\eqref{eq:ref_design}. The columns correspond to the different prediction spaces~$\mathcal Q$ in Figure~\ref{fig:compound_designs}. 
    }
    \label{tab:compound_crit_values}
\end{table}

\begin{table}[h]
    \centering
    \begin{tabular}{c|ccc}
    $\Phi_\mathrm{MSE}$          &$\mathcal Q_1$ & $\mathcal Q_2$ & $\mathcal Q_3$\\ \hline
    $(\mathbf s^*, \mathbf t^*)$ & 0.909 & 0.748 & 0.277 \\
    $(\mathbf s_R, \mathbf t_R)$ & 0.904 & 0.624 & 0.103
    \end{tabular} 
    \caption{Values of $\Phi_\mathrm{MSE}$ for the $\Phi_\mathrm{MSE}$-optimised design~$(\mathbf s^*, \mathbf t^*)$ and the reference design~$(\mathbf s_R, \mathbf t_R)$ from~\eqref{eq:ref_design} in the three scenarios from Figure~\ref{fig:wholistic_designs}.}
    \label{tab:EBLUP_crit_values}
\end{table}

First, we discuss the results in Table~\ref{tab:compound_crit_values}, starting with the $\Phi_I$-criterion (left section of the table). We observe that the values increase from top to bottom, which is expected because of the increasing weight of~$\Phi_\delta$ used to calculate~$(\mathbf s^*_\delta, \mathbf t^*_\delta)$. For prediction in~$\mathcal Q_1$, only the value for~$\delta=\tfrac{5}{6}$ is slightly greater than 1, indicating that the numerically optimised designs are actually less powerful with respect to~$\Phi_I$ in the other cases. This is due to the competing goals of the two criteria. Another notable feature is that the values for~$\mathcal Q_3$ are much larger, which suggests that the reference design is not an ideal choice in these cases. This is supported by the results from the last column of Figure~\ref{fig:compound_ODs_cases} where many spatial points lie directly on the boundary to the prediction region~$\mathcal Q$ rather than being spread out uniformly.

For the middle section that considers the $\Phi_D$-criterion, the values decrease in~$\delta$ as expected. All values are greater than 1, so even for~$\delta=\tfrac{5}{6}$ where very little weight is put on~$\Phi_D$, the performance with respect to said criterion is better than the performance of the reference design. A plausible explanation is that for parameter estimation it is useful to have observations lying close to each other and therefore having higher covariances which are more distinguishable from the measurement errors. The reference design does not provide such configurations. 

Finally, in the last section, all ratios are greater than 1, as expected, with a range between $1.01$ and~$1.36$ depending on the particular scenario. In the case~$\mathcal Q = \mathcal Q_1$ the ratios are higher for lower values of~$\delta$. For~$\mathcal Q=\mathcal Q_3$ the reverse is true, which appears to be due to the larger relative increases for~$\Phi_I$ in those cases. In general, the smallest improvement in performance is achieved for $\mathcal Q = \mathcal Q_1$ with $\delta=\tfrac{5}{6}$, where the numerically optimised design is very similar to the reference design, see Figure~\ref{fig:compound_designs}, bottom-left plot. In general, higher ratios appear to correspond to designs that differ more from the reference design; we observed no cases where similar designs significantly differ in efficiency.

Turning to Table~\ref{tab:EBLUP_crit_values}, it is apparent that the numerically optimised design provides only a small improvement over the space-filling reference design if~$\mathcal Q = \mathcal Q_1$, as the optimised design strongly resembles the reference design. 
However, the situation changes if we are interested in predictions outside the observable design region, i.\,e.~$\mathcal Q = \mathcal Q_2$ or $\mathcal Q = \mathcal Q_3$. Note that especially in the latter case, the reference design~\eqref{eq:ref_design} is again unlikely to perform well.


\section{Simulation Study}  \label{sec6}
In this section, we compare the performance of the numerically optimised designs calculated in the preceding section with the reference design~$(\mathbf s_R, \mathbf t_R)$ from~\eqref{eq:ref_design} by means of a simulation study.  We use the same scenarios as investigated in Section~\ref{sec5}. For each scenario, we simulate the process under different designs using the parametric model~\eqref{eq:ExampleProcessObs}, make predictions and calculate the MSE for the different prediction regions. For better readability, the terms \textit{numerically optimised} and \textit{optimal} will be used interchangeably and always mean the former in the following.

Some optimal designs, for example those shown in Figure~\ref{fig:compound_designs}, contain multiple time points that are practically identical. These are treated as duplicated observations of the same point and taking their average effectively leads to an observation with a reduced measurement-error variance. In order to avoid numerical problems when computing the inverse of the matrix~$\Gamma$ in~\eqref{def:Gamma} due to multiple similar rows, time points which round to the same $0.001^\mathrm{th}$ are combined into a single time point. The measurement-error variance is reduced accordingly for all affected observations, and the information on the number of unified points is considered. Note that this procedure technically reduces information on the measurement-error variance~$\sigma^2$ and subsequently the estimation quality of~$\sigma^2$.

We calculate the MSE for a given prediction region $\mathcal Q$ by first selecting a large finite subset~$\mathcal P\subset\mathcal Q$ of prediction points at which predictions are made and evaluated. 
Then we use a multivariate normal distribution to sample the process simultaneously at the prediction points in~$\mathcal P$ and the points of both designs. 
Joint simulation at all these points would require a very large covariance matrix and would create computational difficulties, especially regarding its inverse. 
We use Monte Carlo methods to avoid this problem: first, we sample $N=625$ points from a uniform distribution on~$\mathcal Q$ to create~$\mathcal P$. 
Then, $\mathcal P$ is partitioned into small sets $\mathcal P_1,\, \ldots,\, \mathcal P_{25}$ of $625/25=25$~points each and, for each set~$\mathcal P_i$, we jointly simulate the process at the points of~$\mathcal P_i$ and the points of both the optimal and the reference design~\eqref{eq:ref_design}. 
This substantially reduces the dimensions involved in subsequent calculations.
We then add measurement error to the process at the design points to create simulated observations, and temporarily set aside the remaining simulated process values.
At this stage, only the observations at the design points and the parametric model are treated as known. 
Separately for each of the two designs, we use the observations to calculate the maximum-likelihood estimates of the model parameters and subsequently predict the process at the points in~$\mathcal P_i$ using the best linear predictor~\eqref{eq:predictorXs0t0} with the estimated parameters.
Finally, predictions are compared to the simulated true process values at~$\mathcal P_i$ that were previously set aside, and the squared errors are saved for each design's predictions. 
This is repeated for all~$\mathcal P_i$ and, after averaging, we receive an empirical MSE value for the numerically optimised design and one for the reference design. 

The whole procedure is repeated 250 times and the resulting average MSE values are presented in Table~\ref{tab:SimulationMSE} together with an error estimate based on the empirical standard deviation of the 250 simulation runs scaled by a factor of~$\tfrac{1}{\sqrt{250}}$. When the difference is significant, the lower MSE is printed in bold for each scenario, marking the better one of the two designs compared. Here, significant means that the $2\sigma$--confidence bands do not overlap, which corresponds to a confidence level of over 95\% under the assumption that a normal approximation is suitable. 

\begin{table}[h]
    \centering
    \begin{tabular}{cc|ccc}
         criterion & design & $\mathcal Q_1$ & $\mathcal Q_2$ & $\mathcal Q_3$ \\
         \hline
         compound      & OD & 0.158(0.001) & \textbf{0.294}(0.002) & \textbf{0.791}(0.009) \\
         $\delta=1/6$  & RD & \textbf{0.097}(<0.001) & 0.381(0.004) & 0.925(0.012) \\ 
         \hline
         compound     & OD & 0.108(0.001) & \textbf{0.274}(0.002) & \textbf{0.734}(0.008) \\
         $\delta=1/2$ & RD & \textbf{0.097}(<0.001) & 0.382(0.003) & 0.905(0.011) \\
         \hline
         compound      & OD & 0.096(<0.001) & \textbf{0.251}(0.002) & \textbf{0.720}(0.008) \\
         $\delta=5/6$  & RD & 0.098(<0.001) & 0.380(0.003) & 0.907(0.010) \\ 
         \hline 
         \hline
         $\Phi_\mathrm{MSE}$~\eqref{eq:msedirect_criterion} 
                & OD & \textbf{0.094}(<0.001) & \textbf{0.250}(0.002) & \textbf{0.729}(0.008) \\
                & RD & 0.098(<0.001) & 0.377(0.003) & 0.901(0.011) 
    \end{tabular}
    \caption{Average simulated MSE for the scenario discussed in Section~\ref{sec5} with the same criteria and regions~$\mathcal Q$, in each case for the numerically optimised design~(OD) of size $m=9$ and $n=15$ and for the reference design~\eqref{eq:ref_design} (RD) of same size. The number in brackets is the empirical standard deviation over the 250~simulation runs.}
    \label{tab:SimulationMSE}
\end{table}

First, consider the upper section of Table~\ref{tab:SimulationMSE} which concerns the compound criterion~$\Phi_\delta$. We note that in two cases with $\mathcal Q=\mathcal Q_1$, the MSE is significantly smaller for the reference design than for the optimal design, only in the case with $\delta=\tfrac{5}{6}$ the optimal design is slightly better, but not significantly. Hence, the optimal design with respect to the compound criterion is not generally better in all cases, especially for low values of~$\delta$ with low focus on prediction.
However, for the other six cases with $\mathcal Q = \mathcal Q_2$ and~$\mathcal Q = \mathcal Q_3$, the numerically optimised design has a significantly smaller MSE.
If we consider the table's lower part which concerns~$\Phi_\mathrm{MSE}$ from~\eqref{eq:msedirect_criterion}, the situation is different: the optimal design performs significantly better for all three cases, that is for prediction in~$\mathcal Q_1$, $\mathcal Q_2$ and~$\mathcal Q_3$.
Thus, in this scenario with a design of size~$9\cdot 15=135$, the criterion~\eqref{eq:msedirect_criterion} seems to perform equally well as the compound criterion with a weight~$\delta$ between $\tfrac{1}{2}$ and~$\tfrac{5}{6}$ for all prediction regions~$\mathcal Q$.

It is also interesting to compare the simulated MSE values in Table~\ref{tab:SimulationMSE} with the theoretical approximations underlying the criterion~\eqref{eq:msedirect_criterion}. 
Since the variance of the process is~1 everywhere and the integration is performed with respect to a probability measure, the approximated integrated MSE is given by $1-\Phi_{\mathrm{MSE}}(\mathbf s,\mathbf t)$. 
For the $\Phi_{\mathrm{MSE}}$-optimal designs, the values obtained from Table~\ref{tab:EBLUP_crit_values} are $0.091$, $0.252$ and $0.723$ for the three prediction regions, compared with the simulated values $0.094$, $0.250$ and $0.729$ in Table~\ref{tab:SimulationMSE}. 
A similarly close agreement is observed for the reference designs. 
These results provide some  numerical evidence that the approximation underlying criterion~\eqref{eq:msedirect_criterion} is accurate in the scenarios considered here, despite neglecting the dependence between the predictor derivatives and the parameter estimation errors.

To investigate the different optimality criteria for designs with fewer observations, the corresponding results are given in Table~\ref{tab:SimulationMSEsmalldata} for much smaller designs of size~$m\cdot n= 24$ rather than~$m\cdot n=135$, on the same observable region $\mathcal S \times \mathcal T = [0,1]^2\times[0,1]$ from~\eqref{eq:prediction_regions_Q}. The reference design from~\eqref{eq:ref_design} is therefore adapted accordingly to 
\begin{equation}\label{eq:ref_design_small}
    \begin{aligned}
        \mathbf s_R &=\Big(\left(\tfrac{1}{4},\tfrac{1}{4}\right), \left(\tfrac{1}{4},\tfrac{3}{4}\right), \left(\tfrac{3}{4},\tfrac{1}{4}\right), \left(\tfrac{3}{4},\tfrac{3}{4}\right)\Big)\T\,, \\
        \mathbf t_R &= \left(\tfrac{1}{12}, \tfrac{3}{12}, \tfrac{5}{12}, \tfrac{7}{12}, \tfrac{9}{12}, \tfrac{11}{12}\right)\T\,.
    \end{aligned}
\end{equation} 

\begin{table}[h]
    \centering
    \begin{tabular}{cc|ccc}
        criterion & design & $\mathcal Q_1$ & $\mathcal Q_2$ & $\mathcal Q_3$ \\
        \hline
        compound      & OD & 0.338(0.003)         & \textbf{0.445}(0.003) & \textbf{0.876}(0.010)\\
        $\delta=1/6$ & RD & \textbf{0.275}(0.003) & 0.584(0.006)          & 1.065(0.014) \\ 
        \hline
        compound     & OD & 0.312(0.002)          & \textbf{0.386}(0.003) & \textbf{0.817}(0.010)\\
        $\delta=1/2$ & RD & \textbf{0.273}(0.003) & 0.574(0.005)          & 1.074(0.013) \\
        \hline
        compound      & OD & 0.283(0.002)         & \textbf{0.390}(0.003) & \textbf{0.824}(0.008) \\
        $\delta=5/6$ & RD & 0.274(0.002)          & 0.587(0.006)          & 1.073(0.012) \\
        \hline 
        \hline
       $\Phi_\mathrm{MSE}$~\eqref{eq:msedirect_criterion} 
                & OD & 0.280(0.002) & \textbf{0.395}(0.003) & \textbf{0.821}(0.010) \\
                & RD & 0.273(0.002) & 0.589(0.006) & 1.069(0.014) 
    \end{tabular}
    \caption{Average simulated MSE for different criteria and regions $\mathcal Q$ as defined in~\eqref{eq:prediction_regions_Q}. The structure is the same as in Table~\ref{tab:SimulationMSE}, here for optimal designs of size $m=4$ and $n=6$ and reference design~\eqref{eq:ref_design_small} of same size.}
    \label{tab:SimulationMSEsmalldata}
\end{table}

The simulated average MSE values are much larger than the ones in Table~\ref{tab:SimulationMSE} which aligns with the lower number of observations. Again, first consider the compound criterion~$\Phi_\delta$ from~\eqref{eq:normalised_mixed_criterion}.
There are still some cases where the reference design is significantly better, that is, it has a smaller MSE, but these are limited to the two cases predicting in~$\mathcal Q_1$ with $\delta=\tfrac{1}{6}$ and~$\delta=\tfrac{1}{2}$. 
The case~$\delta=\tfrac{5}{6}$, which puts more weight on the prediction-focussed criterion~$\Phi_I$, also yields a smaller MSE for the reference design, but the difference is not significant. 
For the other prediction regions which contain unobservable regions, the numerically optimised design consistently has a significantly smaller MSE in all cases, which aligns with the results for the large design.

For the criterion~$\Phi_\mathrm{MSE}$ in the lower part, the situation is similar. For~$\mathcal Q = \mathcal Q_1$, there is no significant difference, but the MSE is slightly smaller for the reference design. In the other two cases, the optimal designs have significantly smaller MSE values. In general, $\Phi_\mathrm{MSE}$ performs similarly to the compound criterion with~$\delta=\tfrac{5}{6}$ and better than the compound criterion with the lower weights. The advantage of the optimal designs is apparent when we predict in non-observable regions, but not for~$\mathcal Q=\mathcal Q_1$ and fewer observations.

\section{Application to ocean surface temperature data}
\begin{figure}[htb]
    \centering
    \includegraphics[width=0.49\linewidth]{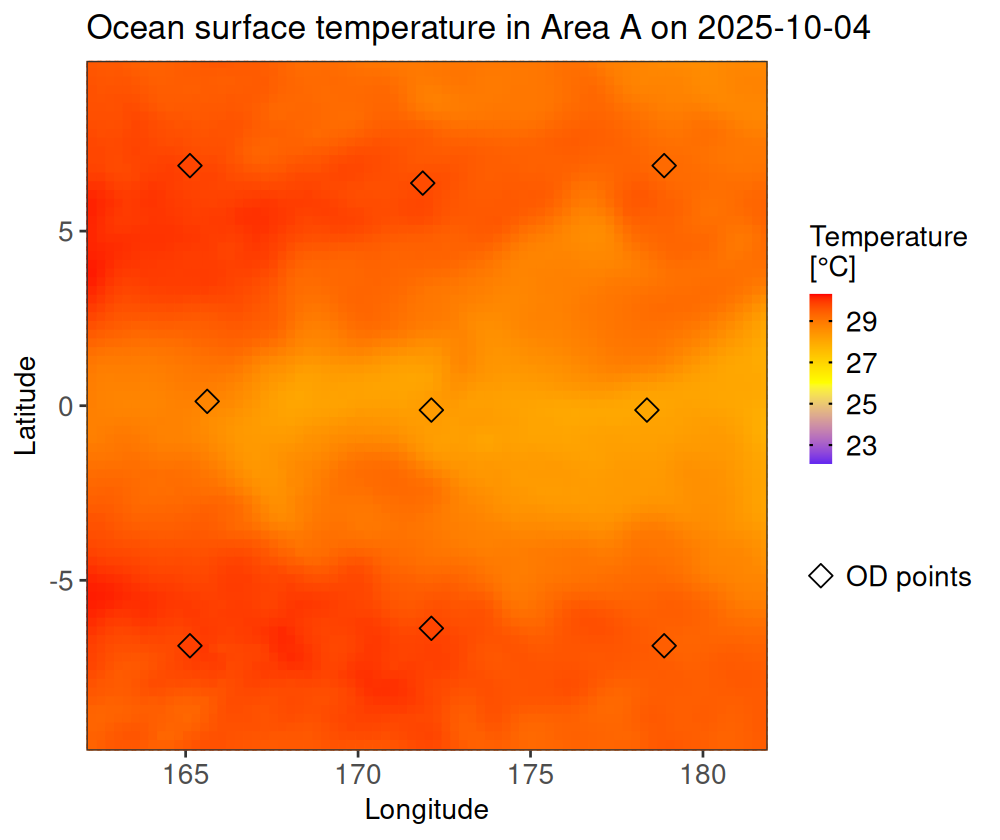}\hfill 
    \includegraphics[width=0.49\linewidth]{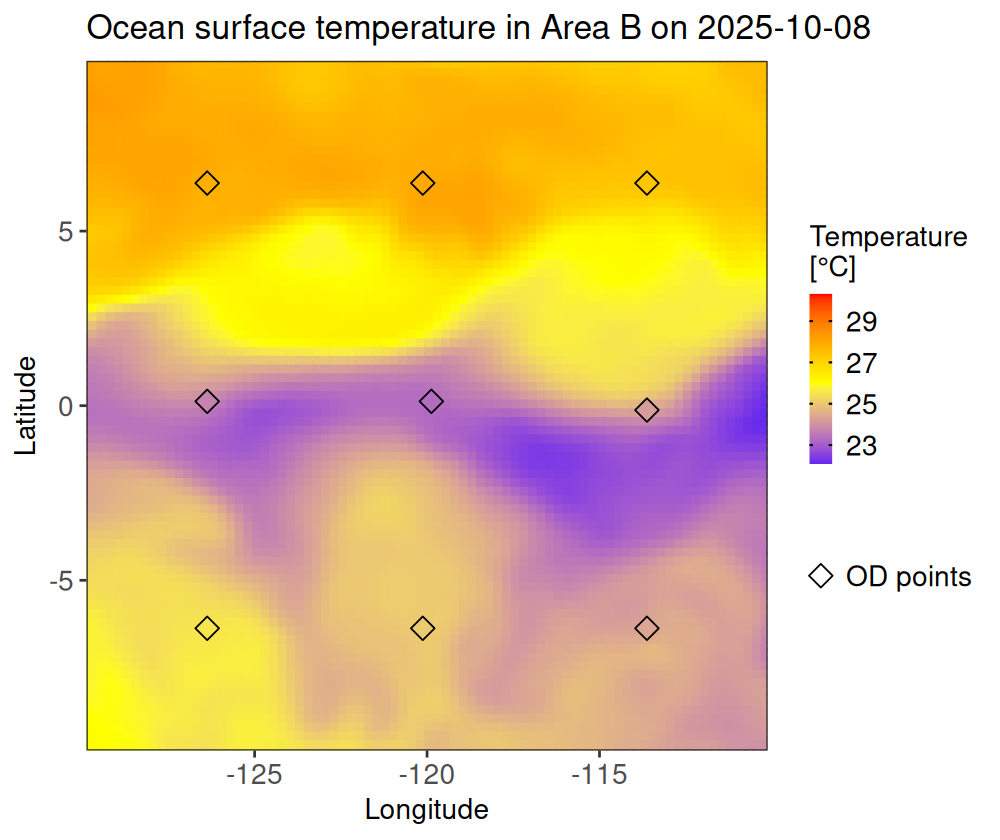}
    \caption{Ocean surface temperatures in Area~A and Area~B on the first day of the respective numerically optimised design. The colour scale represents the temperature in the data set and is consistent across both plots. Diamond points indicate the 9~spatial points of the $\Phi_\mathrm{MSE}$-optimal design
    .}
\label{fig:Colour_map_temperatures}
\end{figure}

We conclude with an application of the developed methodology to real-world data. More specifically, we consider two sections of daily global ocean surface temperature data on a dense grid (see~\citet{OISST}). Area~A, spanning S~10° to N~10° latitude and E~162° to W~178° longitude (treated as E~182° here), lies in the Pacific and does not contain significant landmasses, ensuring there are no missing data due to the absence of ocean. Area~B spans S~10° to N~10° latitude and W~130° to W~110° and also lies in the Pacific, near the coast of South America, but the temperature varies more strongly than in Area~A. As both areas lie around the equator, we assume that the distance between longitudes is constant and identical to that between latitudes. In each area, the data set contains $80\times80$ spatial points on a square grid. For the temporal component, we use the 92~days of October, November, and December~2025 for both areas, leading to two spatio-temporal data sets with identical time points but different spatial regions.
Figure~\ref{fig:Colour_map_temperatures} displays the temperature in both areas in early October 2025.

We suppose that the ocean's surface temperature in the selected spatio-temporal regions can be modelled by a Gaussian process with measurement error as in~\eqref{eq:generalModelWithError}. 
Furthermore, we assume a constant mean and a Gneiting-type covariance function
\begin{equation}\label{eq:Gneiting_with_scale_parameters}
    G((s,t), (s',t')) = \eta^2\left.\exp\left(-\,\left(\frac{\|a(s-s') \|^2}{(|b(t-t')|^{2\alpha}+1}\right)^\kappa\right) \right/ \left(|b(t-t')|^{2\alpha}+1\right)
\end{equation}
where $a,b>0$ are scale parameters and $\eta^2$ is a constant factor modelling the variance of the process, or, from another point of view, a scale parameter for the target variable, here the temperature. For simplicity, we estimate the parameters $a$, $b$, and~$\eta^2$ from the preceding year's (2024) data for the same spatial regions and months by non-linear least squares and treat them as fixed and known during the entire study. The resulting estimates are
\begin{align} 
    \widehat \eta^2_A&=0.496\, (\SI{}{\celsius})^2 & \widehat \eta^2_B&=2.65\, (\SI{}{\celsius})^2 \nonumber\\
    \widehat a_A&=0.255 \,(1^\circ)\inv & \widehat a_B&=0.210 \,(1^\circ)\inv \nonumber\\
    \widehat b_A&=0.0458 \,\tfrac{1}{\mathrm{day}} & \widehat b_B&=0.0000943 \,\tfrac{1}{\mathrm{day}} \label{eq:CS_parameter_estimates_all}\\
    \widehat \alpha_A&=0.969  & \widehat \alpha_B&=0.226 \nonumber\\
    \widehat \kappa_A&=0.518  & \widehat \kappa_B&=1.000\,. \nonumber
\end{align}
As before, the parameters $\alpha$ and $\kappa$ as well as the measurement error variance~$\sigma^2$ and the constant mean~$\mu$ are estimated from observations in the prediction step. 
\citet{OISST} also provide estimates for the measurement error variances at every observation which are approximately constant with an average of 
$\widehat\sigma^2_A=0.015\, (\SI{}{\celsius})^2$ 
in the 2024~data set for Area~A and 
$\widehat\sigma^2_B=0.013\, (\SI{}{\celsius})^2$ 
for Area~B.

\begin{figure}
    \centering
    \includegraphics[width=\linewidth]{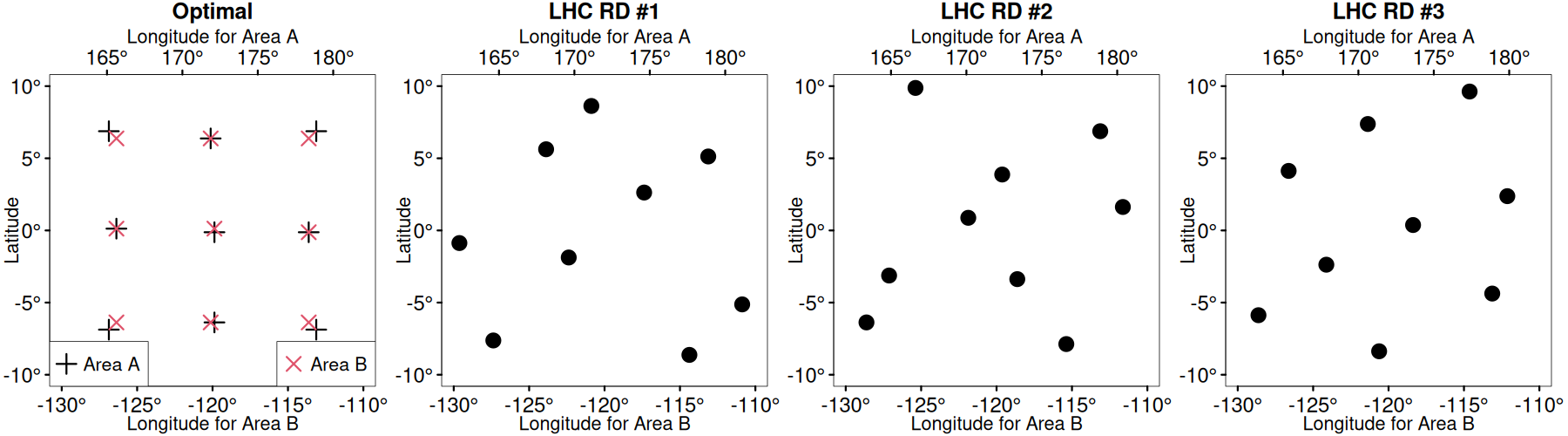}
    \caption{Left: The nine spatial points of the $\Phi_\mathrm{MSE}$-optimal designs, which slightly differ for the two areas due to the different scaling and initial parameter values~\eqref{eq:CS_parameter_estimates_all}. Middle and right: The maximin Latin Hypercube reference designs considered for evaluation. 
    The reference designs only differ between the two areas by a constant shift.}
    \label{fig:CaseStudy_designs}
\end{figure}

Next, we calculate a $\Phi_\mathrm{MSE}$-optimal design for each of the two areas, maximising the criterion~\eqref{eq:msedirect_criterion}, with 9~spatial and 6~temporal points, which gives 54~observations for prediction. For~$\alpha$ and $\kappa$ in the criterion, we use the estimates in~\eqref{eq:CS_parameter_estimates_all} from the corresponding 2024~data set again, and we assume constant measurement error variance equal to the average provided by the respective 2024~data set. The resulting optimal spatio-temporal coordinates are rounded to the nearest observed spatio-temporal point in the data set and depicted for both areas in the left plot of Figure \ref{fig:CaseStudy_designs}. Then we use these 54~observations to predict the temperatures at 100\,000 randomly selected points out of the 588\,800 points available in the 2025~data set. We follow the same procedure as in Section~\ref{sec6}, that is, we use the observations to calculate maximum-likelihood estimators for $\mu$, $\alpha$, $\kappa$ and~$\sigma^2$ and then use them in the best linear predictor~\eqref{eq:predictorXs0t0}. Finally, we calculate the mean squared error over these predictions with respect to the real observations.

This process is repeated for three reference designs.  
For these designs we use equidistant time points and spatial points from maximin Latin Hypercube designs, which are provided by the function \texttt{maximinLHS} from the \texttt{lhs}~package in \textsf{R} \citep{R_lhs}, with a custom lower bound for the minimal distance, ensuring an adequate spread. This design is again rounded to the nearest observed points, and the three reference designs used are displayed in the three right plots of Figure~\ref{fig:CaseStudy_designs}.

Empirical MSE results are given in Table~\ref{tab:case_study}. We can see that the results based on the optimal design are for both areas better than those produced by the reference designs. While the difference for Area~A is merely slight compared to reference design \#3, the prediction quality is greatly improved by the optimal design compared to all three reference designs for Area~B. 

\begin{table}[ht]
    \centering
    \begin{tabular}{c|c|cccc}
        \multirow{2}{*}{Scenario} & \multirow{2}{*}{OD [$(\SI{}{\celsius})^2$]} & \multicolumn{3}{c}{LHC-RDs [$(\SI{}{\celsius})^2$]} \\
        && \#1 & \#2 & \#3 
                                    \\\hline
            A & 0.159 & 0.227 & 0.284 & 0.163 \\
            B & 0.507 & 1.145 & 1.156 & 0.851
    \end{tabular}
    \caption{Empirical mean squared error (MSE) of the predictions based on a $\Phi_\mathrm{MSE}$-optimal design~(OD) and multiple maximin Latin Hypercube reference designs (LHC-RD). All designs consist of 9~spatial and 6~temporal points, in total 54~observations each. Scenario~A corresponds to the data set with observations between longitudes E~162° and W~178°, while scenario~B is the data set covering W~130° to W~110°.}
    \label{tab:case_study}
\end{table}

In some scenarios, the maximum-likelihood parameter estimates for~$\alpha$ or~$\kappa$ were close to zero and lower than the estimates from the complete 2024~data set~\eqref{eq:CS_parameter_estimates_all}. This suppresses the temporal or spatial part of the covariance structure, respectively. In some other cases, the measurement error variance was overestimated. The common consequence is that the resulting predictions display almost constant behaviour in time or space. A possible resolution to this difficulty might involve a different parametric model for this data set, for example a spatially anisotropic model (see the temperature Figure~\ref{fig:Colour_map_temperatures}).
Further improvements in prediction accuracy might also be achieved by allowing for a non-constant mean function in the model.

\subsection*{Acknowledgements}
\addcontentsline{toc}{section}{Acknowledgements}
This research was funded as part of TRR 391 Spatio-temporal Statistics for the Transition of Energy and Transport (520388526) by the Deutsche Forschungsgemeinschaft (DFG, German Research Foundation).
Some calculations for this publication were performed on the HPC cluster Elysium of the Ruhr University Bochum, subsidised by the DFG (INST 213/1055-1).

\addcontentsline{toc}{section}{References}
{\small
\setlength{\bibsep}{0pt}
\bibliographystyle{my-bibstyle} 
\bibliography{bibliography}
}

\appendix

\section{Further proofs}
\label{app:proofs}

\subsection{Proof of Proposition \ref{prop1}}\label{app:proof_prop1}
For the linear prediction of the process at some site~$(s_0,t_0)$ based on a given design~$(\mathbf{s,t})$, we consider
\begin{equation} \label{eq:LinAnsatz}
{ \widetilde X(s_0,t_0)_{|(\mathbf s, \mathbf t)} = }
a + \mathbf{b} \T \Uvec = a(s_0,t_0) + \sum_{i=1}^m \mathbf b_i(s_0,t_0)\T \mathbf U_{i|\mathbf t}\,,
\end{equation}
where $a \in \mathbb R$ and $\mathbf{b}\coloneqq (\mathbf b_1\T,\, \ldots,\, \mathbf b_m\T)\T \in \mathbb R^{mn}$ ($\mathbf b_i \in \mathbb R^n;\ j=1,\, \ldots,\, n$). With this notation, the MSE can be rewritten as
\begin{equation}\label{eq:PredMSE_ab}
    \MSE(a,b) = \Exp\left[\left(X(s_0,t_0) - \widetilde X(s_0,t_0)_{|(\mathbf s, \mathbf t)}\right)^2\right] = \Exp\left[\left(X(s_0,t_0) - a - \mathbf b\T \Uvec\right)^2\right]\,
\end{equation} 
and a straightforward calculation (taking derivatives and setting these to zero) gives 

\begin{align*}
\mathbf b^* &=\mathbf b(s_0,t_0) = \Cov(\Uvec)\inv \Cov\big(\Uvec, X(s_0,t_0)\big)    \\
a^*&=a(s_0,t_0) = \Exp[X(s_0,t_0)] - \Cov\big(X(s_0,t_0), \Uvec\big) \Cov(\Uvec)\inv \Exp[\Uvec]
\end{align*}
for the parameters minimising~\eqref{eq:PredMSE_ab}.
Therefore, the optimal predictor~\eqref{eq:LinAnsatz} depends only on the mean and covariance structure of the spatio-temporal process~$X$ as well as the variances of the measurement errors~$\varepsilon_{i,j}$ and is given by 
\begin{equation}\label{eq:appendix_predictorXs0t0}
    \widehat X(s_0,t_0)_{|(\mathbf s, \mathbf t)} = \Exp[X(s_0,t_0)] + \Cov\big(X(s_0,t_0), \Uvec\big) \Cov(\Uvec)\inv (\Uvec-\Exp[\Uvec])\,.
\end{equation}
This gives the optimal prediction error 
\begin{align*}
    &\mathrm{MSE}^*(s_0,t_0)_{|(\mathbf{s,t})}
     = \mathrm{MSE(a^*,\mathbf b^*)}
      = \Exp \left(X(s_0,t_0)-\widehat X(s_0,t_0)_{|(\mathbf s, \mathbf t)}\right)^2 \\
    &=\begin{multlined}[t]
        \Exp \Big[X(s_0,t_0)-\Exp[X(s_0,t_0)] 
        - \Cov(X(s_0,t_0), \Uvec) \Cov(\Uvec)\inv (\Uvec-\Exp[\Uvec])\Big]^2
    \end{multlined}\\
    &= 
    \Exp \Big[X(s_0,t_0)-\Exp[X(s_0,t_0)]\Big]^2 \!\!+ \Exp\Big[\Cov(X(s_0,t_0), \Uvec) \Cov(\Uvec)\inv (\Uvec-\Exp[\Uvec])\Big]^2 \\
    &\qquad    -2\Exp\Big[\big(X(s_0,t_0)-\Exp[X(s_0,t_0)]\big)\Cov(X(s_0,t_0), \Uvec)  \Cov(\Uvec)\inv (\Uvec-\Exp[\Uvec])\Big]
    \\
    &= \Var(X(s_0,t_0)) - \Cov(X(s_0,t_0), \Uvec) \Cov(\Uvec)\inv \Cov(\Uvec, X(s_0,t_0)) \,,
\end{align*}
which proves~\eqref{eq:PredMSEformula}.
For a proof of~\eqref{eq:MSE_decomposition} note that
    \begin{align}
\Var&\left(\widehat X(s_0,t_0)_{|(\mathbf s, \mathbf t)}\right)\nonumber \\
&=\Cov\big(X(s_0,t_0), \Uvec\big) \Cov(\Uvec)\inv\Cov\left( \Uvec\right)\Cov(\Uvec)\inv \Cov\big(\Uvec, X(s_0,t_0)\big) \nonumber\\
&= \Cov\big(X(s_0,t_0), \Uvec\big) \Cov(\Uvec)\inv\Cov\big(\Uvec, X(s_0,t_0)\big) \label{eq:PredCov}\, 
\end{align}
and the statement follows from~\eqref{eq:PredMSEformula}.

\subsection{Proof of Proposition \ref{prop:single-pair-I-optimal}}\label{app:proof_single-pair-I-optimal}
In this proof, we use the notations $u_k\coloneqq u(t_k),\ v_k\coloneqq v(t_k)$, denote $q_k\coloneqq u_k/v_k = u(t_k)/ v(t_k)$ and note that $q_1<\ldots<q_n$.
    For a given a vector~$\mathbf t =(t_1,\, t_2,\, \ldots,\, t_n)\T $ of ordered observation times $t_1 < t_2 < \ldots < t_n$, the covariance matrix of the observations is given by
\begin{equation}\label{eq:GammaMarkovKernelGeneralMatrix}
\Gamma_{\temporal|\mathbf t} = 
\begin{pmatrix}
 u_1 v_1 &  u_1 v_2 &  u_1 v_3 & \cdots &  u_1 v_n \\
 u_1 v_2 &  u_2 v_2 &  u_2 v_3 & \cdots &  u_2 v_n \\
 u_1 v_3 &  u_2 v_3 &  u_3 v_3 & \cdots &  u_3 v_n \\
\vdots & \vdots & \vdots & \ddots & \vdots \\
 u_1 v_n &  u_2 v_n &  u_3 v_n & \cdots &  u_n v_n
\end{pmatrix}\,.
\end{equation}
 By Lemma~A.1 of \citet{Pepelyshev} the inverse matrix of $\Gamma_{\temporal|\mathbf t}$ is given by 
\begin{align*}
\Gamma_{\temporal|\mathbf t}\inv&= 
\begin{pmatrix}
\frac{u_2}{u_1v_1v_2(q_2-q_1)}& \frac{-1}{v_1v_2(q_2-q_1)} &                                         &         \\
\frac{-1}{v_1v_2(q_2-q_1)}    & \frac{q_3-q_1}
                                 {v_2^2(q_3-q_2)(q_2-q_1)} & \frac{-1}{v_2v_3(q_3-q_2)}              &  \hspace{20mm}       \\
                              & \frac{-1}{v_2v_3(q_3-q_2)} & \frac{q_4-q_2}{v_3^2(q_4-q_3)(q_3-q_2)} & \ddots  \\
                              &                            &  \ddots                                 & \ddots  \\
\end{pmatrix}\\
&= 
\begin{pmatrix}
          & \ddots                                        &                                                              &                                    \\
  \ddots  & \ddots                                        &  \frac{-1}{v_{n-1}v_{n-2}(q_{n-1}-q_{n-2})}                  &                                    \\
   \hspace{15mm}       &  \frac{-1}{v_{n-1}v_{n-2}(q_{n-1}-q_{n-2})}   &  \frac{q_n-q_{n-2}}{v_{n-1}^2(q_n-q_{n-1})(q_{n-1}-q_{n-2})} & \frac{-1}{v_nv_{n-1}(q_n-q_{n-1})} \\
          &                                               &  \frac{-1}{v_nv_{n-1}(q_n-q_{n-1})}                          & \frac{1}{v_n^2(q_n-q_{n-1})}       \\
\end{pmatrix}
\end{align*}
%
and for $t_k < t \leq t_{k+1}$ (with $t_0\coloneqq 0$ and $t_{n+1}\coloneqq\infty$) we can write $\gamma_{|\mathbf t}(t)$ as
\begin{equation}\label{eq:gammageneral}
    \gamma_{|\mathbf t}(t)=\big(
    C_\temporal(t_1,t),\ 
    \ldots,\ 
    C_\temporal(t_n,t)
    \big)^\mathrm{T}
    =\big(
    u_1v_t,\ 
    \ldots,\ 
    u_kv_t,\ 
    u_tv_{k+1},\ 
    u_tv_{k+2},\ 
    \ldots,\ 
    u_tv_n
    \big)^\mathrm{T}.
\end{equation}
In the case $t < t_1$, we obtain from this representation
$$
\Gamma_{\temporal|\mathbf t}\inv \, \gamma_{|\mathbf t}(t) = \begin{pmatrix}
    \frac{u_2u_tv_1}{u_1v_1v_2(q_2-q_1)} - \frac{u_tv_2}{v_1v_2(q_2-q_1)}\\
    -\frac{u_tv_1}{v_1v_2(q_2-q_1)} + \frac{(q_3-q_1)u_tv_2}{v_2^2(q_3-q_2)(q_2-q_1)} - \frac{u_tv_3}{v_2v_3(q_3-q_2)} \\
    -\frac{u_tv_2}{v_2v_3(q_3-q_2)} + \frac{(q_4-q_2)u_tv_3}{v_3^2(q_4-q_3)(q_3-q_2)}-\frac{u_tv_4}{v_3v_4(q_4-q_3)}\\
    \vdots \\
     -\frac{u_tv_{n-1}}{v_nv_{n-1}(q_n-q_{n-1})}+\frac{u_tv_n}{v_n^2(q_n-q_{n-1})} \\
\end{pmatrix}
= \frac{u_t}{u_1}\begin{pmatrix}
    1\\0\\0\\ \vdots \\
    0\\
    \end{pmatrix}\,,
    $$
    which gives 
    $$
    \gamma_{|\mathbf t}(t) \, \Gamma_{\temporal|\mathbf t}\inv \, \gamma_{|\mathbf t}(t)= 
    u_tv_1\cdot\frac{u_t}{u_1}= \frac{u_t^2}{q_1} \,.
    $$
The case $t_k \leq t < t_{k+1}$ with $k\in\{1,\, \ldots,\, n-1\}$ leads to
\begin{align*}
\Gamma_{\temporal|\mathbf t}\inv \, \gamma_{|\mathbf t}(t) &= \begin{pmatrix}
    \vdots\\
    -\frac{u_{k-2}v_t}{v_{k-2}v_{k-1}(q_{k-1}-q_{k-2})} + \frac{(q_{k}-q_{k-2})u_{k-1}v_t}{v_{k-1}^2(q_{k}-q_{k-1})(q_{k-1}-q_{k-2})} - \frac{u_kv_t}{v_{k-1}v_{k}(q_{k}-q_{k-1})} \\
    -\frac{u_{k-1}v_t}{v_{k-1}v_{k}(q_{k}-q_{k-1})} + \frac{(q_{k+1}-q_{k-1})u_kv_t}{v_{k}^2(q_{k+1}-q_{k})(q_{k}-q_{k-1})} - \frac{u_tv_{k+1}}{v_{k}v_{k+1}(q_{k+1}-q_{k})} \\
    -\frac{u_{k}v_t}{v_{k}v_{k+1}(q_{k+1}-q_{k})} + \frac{(q_{k+2}-q_{k})u_tv_{k+1}}{v_{k+1}^2(q_{k+2}-q_{k+1})(q_{k+1}-q_{k})} - \frac{u_tv_{k+2}}{v_{k+1}v_{k+2}(q_{k+2}-q_{k+1})} \\
    -\frac{u_tv_{k+1}}{v_{k+1}v_{k+2}(q_{k+2}-q_{k+1})} + \frac{(q_{k+3}-q_{k+1})u_tv_{k+2}}{v_{k+2}^2(q_{k+3}-q_{k+2})(q_{k+2}-q_{k+1})} - \frac{u_tv_{k+3}}{v_{k+2}v_{k+3}(q_{k+3}-q_{k+2})} \\
    \vdots\\
\end{pmatrix}\\
&= \frac{1}{v_kv_{k+1}(q_{k+1}-q_k)}\begin{pmatrix}
    \cdots& u_{k+1}v_t-u_tv_{k+1}&
    u_tv_k-u_kv_t&
    \cdots
\end{pmatrix}\T,
    \end{align*}
    and therefore 
    $$
    \gamma_{|\mathbf t}(t) \, \Gamma_{\temporal|\mathbf t}\inv \, \gamma_{|\mathbf t}(t)= 
    \frac{v_t^2(q_t-q_k)^2}{q_{k+1}-q_k}+ q_kv_t^2 =
     v_t^2\frac{(q_{k+1}-q_t)q_k + (q_t-q_k)q_t}{(q_{k+1}-q_k)} 
     \,.
    $$
Finally, in the case $t_n\leq t$ we receive
\begin{align*}
\Gamma_{\temporal|\mathbf t}\inv \, \gamma_{|\mathbf t}(t) & = \begin{pmatrix}
    \vdots \\
    -\frac{u_{n-2}v_t}{v_{n-2}v_{n-1}(q_{n-1}-q_{n-2})} + \frac{(q_{n}-q_{n-2})u_{n-1}v_t}{v_{n-1}^2(q_{n}-q_{n-1})(q_{n-1}-q_{n-2})} - \frac{u_nv_t}{v_{n-1}v_{n}(q_{n}-q_{n-1})} \\
    -\frac{u_{n-1}v_t}{v_{n-1}v_{n}(q_{n}-q_{n-1})} + \frac{u_nv_t}{v_{n}^2(q_{n}-q_{n-1})}\\
\end{pmatrix} \\
& = \frac{v_t}{v_n} \begin{pmatrix} 
    \vdots \\
    0\\1
\end{pmatrix}
\end{align*}
as well as
$$
    \gamma_{|\mathbf t}(t) \, \Gamma_{\temporal|\mathbf t}\inv \, \gamma_{|\mathbf t}(t)= 
    u_nv_t\cdot\frac{v_t}{v_n}= q_nv_t^2 \,.
    $$
From these calculations the assertion~\eqref{eq:gammmaGammainvgammaTriangularGeneral} follows, and the remaining statement in Proposition~\ref{prop:single-pair-I-optimal} follows by a simple integration.

\subsection{Proof of Theorem~\ref{thm:OrnsteinUhlenbeck-I-optimal}}\label{app:proof_OrnsteinUhlenbeck-I-optimal}
Just as in the proof of Theorem~\ref{thm:MaternKernel-I-optimal}, the scale parameter $\theta>0$ and the constant~$\tfrac{\eta^2}{2}$ can both be set to 1. Then we can write the covariance function in the form of~\eqref{eq:Triangular_kernel_temporal}
choosing $u(t)=( e^{t} - e^{-t} )$ and  $v(t)= e^{-t}$ and we obtain from Proposition~\ref{prop:single-pair-I-optimal} and a basic calculus that 

\begin{align}
    \Phi_{I}^\temporal ({\mathbf{t}})
    &= n-\frac{2t_1}{e^{2 t_1}-1}+\frac{1}{2}\left(e^{-2t_\mathrm{max}}-e^{-2(t_\mathrm{max}-t_n)}\right) - 2\sum_{k=1}^{n-1} (t_{k+1}-t_k)\frac{ e^{2 t_k}}{e^{2 t_{k+1}}-e^{2 t_k}} \,.
\end{align}
This is very similar to~\eqref{eq:IntgammaGammagamma-exponential} apart from the term involving~$t_1$ and a constant summand, and the derivatives with respect to~$t_2,\, \ldots,\, t_{n}$ therefore yield the same necessary conditions for the \mbox{$\Delta_k\coloneqq t_{k+1}-t_k$}: 
\begin{gather}
\label{eq:OU_condition_1_all_delta_equal}
\forall\ k \leq n-1:\ \Delta_k = \mathrm{const.} \eqqcolon \Delta \\
\label{eq_OU_condition_2}
T\coloneqq t_\mathrm{max}-t_n = -\frac{1}{2}\log\left(2\frac{(2 \Delta -1)e^{2\Delta}+1}{(e^{2\Delta} - 1)^2}\right)
\end{gather}

\noindent In contrast, the derivative with respect to the first design points~$t_1$ yields 
    \begin{align*}
         \frac{\partial}{\partial t_1} \Phi_{I}^\temporal (\mathbf t) &= \left( \frac{4(t_{1}-0)e^{2t_1}e^{2\cdot0}}{\left(e^{2t_{1}}-e^{2\cdot0}\right)^2}-\frac{2e^{2\cdot0}}{e^{2t_{1}}-e^{2\cdot0}}\right) 
            - \left(\frac{4 (t_{2}-t_1) e^{2 t_{2}}e^{2 t_{1}}}{(e^{2 t_{2}} - e^{2 t_{1}})^2} - \frac{2e^{2 t_{1}}}{e^{2 t_{2}} - e^{2 t_{1}}}\right)
    \end{align*} 
so by the arguments already provided in the proof of Theorem~\ref{thm:MaternKernel-I-optimal} the condition~\eqref{eq:OU_condition_1_all_delta_equal} also holds for~$\Delta_0\coloneqq t_1 - 0$. This proves the general structure of~\eqref{eq:EquidistOptimalDesignOUCovIOptimal}, and after a linear coordinate transformation 
$\mathbf t \mapsto \left(t_1,\, \Delta_1,\, \ldots,\, \Delta_{n-1}\right)\T$ the Hessian matrix has the same structure as in Theorem~\ref{thm:MaternKernel-I-optimal} (it is in fact identical apart from the first entry) and is therefore negative definite which proves that the solution is a maximising design.

\noindent Finally, the condition~\eqref{eq:OU-Process_single_condition} follows readily from~\eqref{eq_OU_condition_2} and the fact that~$t_n=n\Delta$, and uniqueness of the design is a consequence of the uniqueness of the solution to the conditions by the same argument made in the aforementioned proof.

\subsection{Telephone line functions}

\begin{figure}
    \centering
    \includegraphics[width=\linewidth]{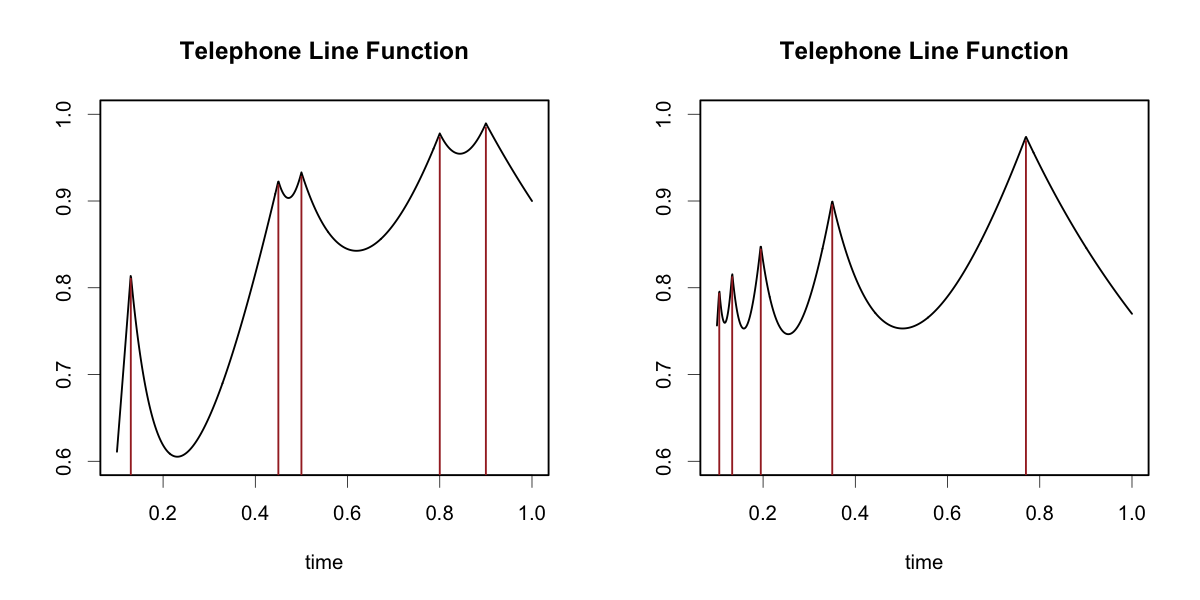}
    \caption{Example of a telephone line function for two different designs. The brown, vertical lines at $t_1,\, \ldots,\, t_5$ illustrate the imaginary telephone poles. The function plotted is the one given in~\eqref{eq:R2BrownianMotion} on~$[0.1,1]$ multiplied by~$t^{0.1}$. Comparing the local minima gives an intuitive understanding of Lemma~\ref{lem:IfEqualPointItsMax}.
}
    \label{fig:TelephoneLineFunction}
\end{figure}

In the calculation of marginal $\mathrm{MM}_\temporal$-optimal designs, a particular kind of function can arise. We investigate some of its properties in the following.
\begin{definition}
Consider a continuous, piecewise defined function~$T:\, \mathcal T \times \mathcal{D_T} \rightarrow \Real$
\begin{align*}
(t;\,t_1,\, \ldots,\, t_n)\T \mapsto \begin{cases}
    f(t;\,t_1)\,, & t\leq t_1\,,\\
    g_k(t;\, t_k,\, t_{k+1})\,, & t_k\leq t\leq t_{k+1},\ k=1,\, \ldots,\,  n-1\,,\\
    h(t;\, t_n)\,, & t_n\leq t\,.
\end{cases}\end{align*}
with $\mathcal{T}=[t_{\mathrm{min}},t_\mathrm{max}]$, the design space $\mathcal{D_T} = \{(t_1,\, \ldots,\, t_n)\T\in\mathcal T^n\mid t_1 < \ldots< t_n\}$ and functions \mbox{$f, h:\mathcal{T}^2\rightarrow \Real$} and $g_k:\mathcal{T}^3\rightarrow \Real$.
Let the minima with respect to~$t$ on the pieces be denoted by $M_1(t_1)$, $M_{k+1}(t_k,t_{k+1})$, $k=1,\, \ldots,\, n-1$,
and $M_{n+1}(t_n)$. If $M_1$~is strictly decreasing in~$t_1$, furthermore each $M_k$~is strictly increasing in~$t_k$ and strictly decreasing in~$t_{k+1}$ and $M_{n+1}$~is strictly increasing in~$t_n$, we call~$T$ a \emph{telephone line function}. The idea is that $T$~has the shape of an overhead telephone line (if the function is convex on the pieces) where $t_1,\, \ldots,\, t_n$ are the positions of the support poles, as illustrated in Figure~\ref{fig:TelephoneLineFunction}.
\end{definition}

\noindent
We can make the following statement about maximisers of telephone line functions:
\begin{lemma}\label{lem:IfEqualPointItsMax}
Consider a telephone line function~$T$ with minima as named above and its global minimum with respect to~$t$, denoted by~$M(t_1,\, \ldots,\, t_n)$. 
If a point~$(t_1^*,\, \ldots,\, t_n^*)\T \in \mathcal{D_T}$ exists such that 
$$M_1(t_1^*) = M_2(t_1^*,t_2^*)=\ldots = M_{n+1}(t_n^*)\eqqcolon M_0\,,$$ 
then this point is the unique global maximiser of~$M(t_1,\, \ldots,\, t_n)$.
\end{lemma}
\begin{proof}
    Consider any point~$(r_1,\, \ldots,\, r_n)\T\in\mathcal{D_T}$ such that $M(r_1,\, \ldots,\, r_n)\geq M_0$\,. Due to $$M_1(t_1^*)=M_0\leq M(r_1,\, \ldots,\, r_n)=\min\{M_1(r_1),\ \ldots\ \}\leq M_1(r_1)$$ and the strict monotonicity of~$M_1$ it must hold that~$r_1\leq t_1^*$. Then it follows that $$M_2(r_1,t_2^*)\leq M_2(t_1^*,t_2^*)=M_0\leq M_2(r_1,r_2)$$ where the first inequality is derived from~$r_1\leq t_1^*$ and is strict if and only if~$r_1 \neq t_1^*$. It follows from strict monotonicity of~$M_2(r_1,\cdot)$ that~$r_2\leq t_2^*$, and we especially get that $r_1\neq t_1^*$ implies $r_2\neq t_2^*$. Iterative application of this argument to~$M_3,\, \ldots,\, M_{n}$ gives that
    $$\forall\, k\in\{1,\, \ldots,\, n\}:\ r_k\leq t_k^*$$ 
    where, for some~$K\in\{0,\, \ldots,\, n\}$, the first~$K$ expressions are equalities and all others are strict inequalities.
    Now we can reapply the initial argument to~$M_{n+1}$ and get
    $$M_{n+1}(t_n^*) = M_0 \leq M_{n+1}(r_n) $$
    which yields~$r_n\geq t_n^*$ due to strict monotonicity. Thus, we must have~$r_n=t_n^*$, therefore $K=n$ and consequently $(r_1,\, \ldots,\, r_n) = (t_1^*,\, \ldots,\, t_n^*)$ which shows that this is the unique global maximiser.
\end{proof}

\section{\(\Phi\sb{\mathrm{MSE}}\)-optimal designs for varying parameters}\label{app:other_parameters}
In Sections~\ref{sec5} and~\ref{sec6}, we considered multiple scenarios for a Gaussian process with constant mean and a Gneiting covariance function~\eqref{eq:gneiting} [or \eqref{eq:gneiting_appendix}] with parameters~$\alpha,\kappa = 0.75$. The choice of the parameters' values is not motivated by a specific reason, therefore it might be interesting to investigate how the optimal design changes if the parameters are chosen differently. 

\begin{figure}
    \centering
    \includegraphics[width=1\linewidth]{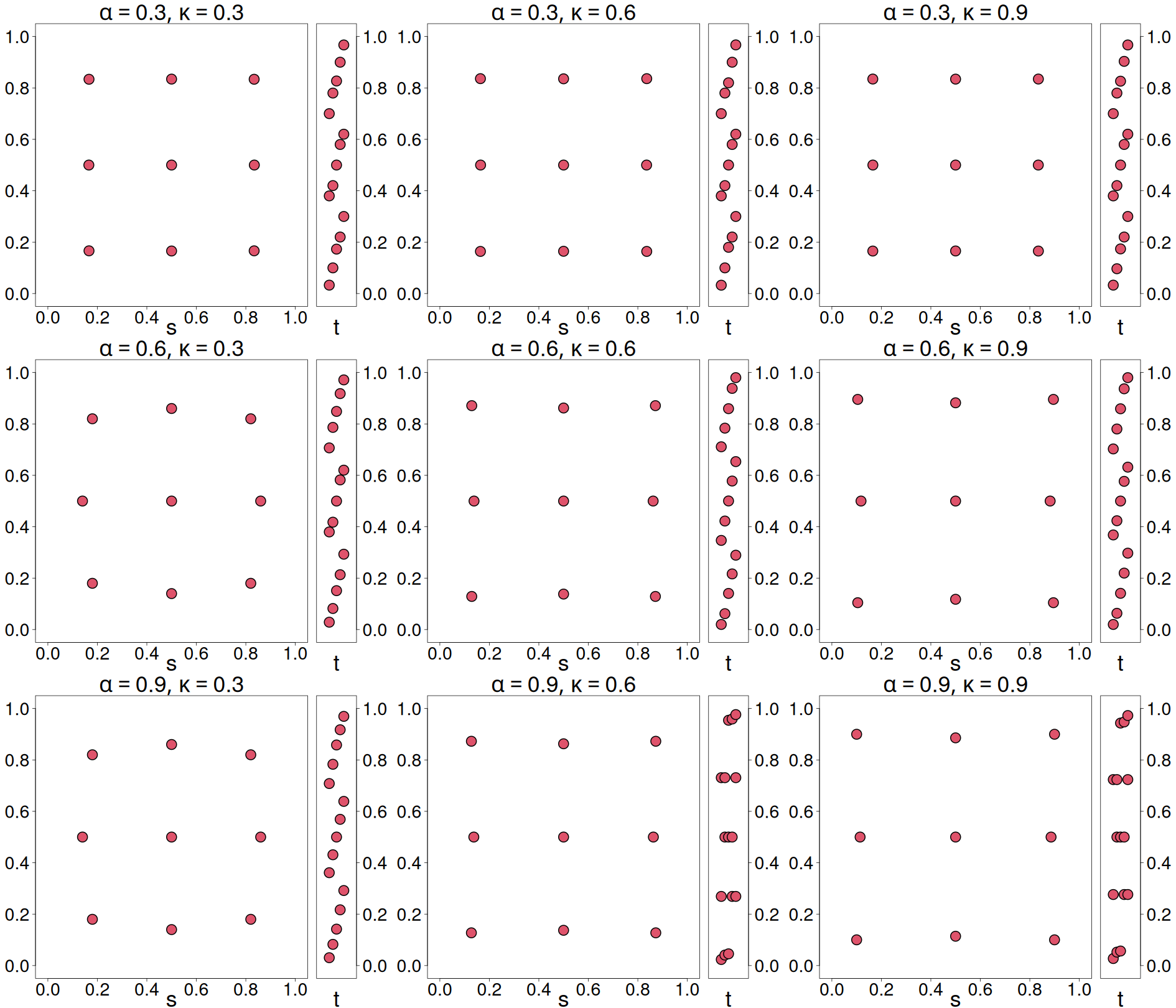}
    \caption{$\Phi_\mathrm{MSE}$-optimal designs~\eqref{eq:msedirect_criterion} on~$\mathcal S\times \mathcal T = [0,1]^2 \times [0,1]$ with $m=9$ spatial and $n=15$ temporal points and $\mathcal Q=\mathcal Q_1=\mathcal S\times\mathcal T$. The underlying process's covariance function is the Gneiting-type one defined in~\eqref{eq:gneiting} and the plots show the situation for varying parameters $\alpha, \kappa\in(0,1]$, and the variance of the measurement error is~$0.3$ everywhere.}
    \label{fig:parameter_scenarios}
\end{figure}

Figure~\ref{fig:parameter_scenarios} displays nine $\Phi_\mathrm{MSE}$-optimal designs for prediction in~$\mathcal Q_1=\mathcal S\times\mathcal T$ with different choices of~$\alpha$ and~$\kappa$, indicated above the plots. This scenario corresponds to the bottom-left plot in Figure~\ref{fig:compound_ODs_cases}. The designs are generally similar to each other. In particular, in the cases with $\alpha=0.3$ the optimal design strongly resembles the equidistant reference design~\eqref{eq:ref_design}. For the other cases, there are small deviations in the spatial and/or the temporal domain which is most notable for~$(\alpha, \kappa)=(0.9,0.6)$ and $(\alpha, \kappa)=(0.9,0.9)$. The bottom-left plot in Figure~\ref{fig:compound_ODs_cases} with~$(\alpha, \kappa)=(0.75,0.75)$ fits well within this pattern.

\section{Gneiting covariance function derivatives and Fisher Information}
Consider the covariance function \label{app:GneitingCovFunction}
\begin{align}\label{eq:gneiting_appendix}
G((s,t), (s',t')) = \left.\exp\left(-\left(\frac{\|s-s' \|^2}{(|t-t'|^{2\alpha}+1}\right)^\kappa\right) \right/ \left(|t-t'|^{2\alpha}+1\right)
\end{align}
with parameters $0<\alpha, \kappa \leq 1$. We abbreviate $\mathbf h \coloneqq s_s'$ and~$u\coloneqq t-t'$. 
Then we have
\begin{align*}
    \frac{\partial G(\mathbf h, u)}{\partial \alpha}&= G(\mathbf h, u)\frac{2|u|^{2\alpha}\log|u|  }{\left(|u|^{2\alpha}+1\right)} \left(\kappa\left(\frac{\|\mathbf h \|^2}{(|u|^{2\alpha}+1}\right)^\kappa -1 \right)\\
    \frac{\partial G(\mathbf h, u)}{\partial \kappa}&=-G(\mathbf h, u)\cdot\left(\frac{\|\mathbf h \|^2}{(|u|^{2\alpha}+1}\right)^\kappa\cdot\log\left(\frac{\|\mathbf h \|^2}{(|u|^{2\alpha}+1}\right)
\end{align*}
with the limits

$$\lim_{|u|\rightarrow 0} \frac{\partial G(\mathbf h, u)}{\partial \alpha} = 0\,,
\qquad \qquad 
\lim_{\|\mathbf h\|\rightarrow 0} \frac{\partial G(\mathbf h, u)}{\partial \kappa} = 0\,.$$

\noindent
Now consider the common situation in which the design consists of $m$ spatial points and $n$ time points. We incorporate a parametric estimation step for the above covariance function's parameters. Thus, we can write
$\mathbf U \sim\mathcal N (\mu \mathbf 1, \Gamma)$ for the vector of observations~$\mathbf U$ with a constant mean $\mu\in\Real$ 
and covariance matrix $\Gamma = (G_{k,\ell})_{1\leq k,\ell\leq mn} + \sigma^2 \mathbf I$ including a measurement error with fixed variance~$\sigma^2$. Here,  $G_{k,\ell}=G\left(\mathbf s_{S(k)}-\mathbf s_{S(\ell)},\, t_{T(k)}-t_{T(\ell)}\right)$, where $S(k)$ and $T(k)$ are the spatial and temporal index corresponding to the $k^\mathrm{th}$ observation, for example 
\begin{gather*}
S(1) = \ldots = S(n) = 1,\ S(n+1)=\ldots=S(2n-1)=2,\, \ldots \\
T(1)=T(n+1)=\ldots=1,\ T(2)=T(n+2)=\ldots=2,\,\ldots\end{gather*}
in case of a lexicographically ordered design 
$$
\big\{
(\mathbf s_1, t_1),\ 
(\mathbf s_1, t_2),\ 
\ldots,\ 
(\mathbf s_1, t_n),\ 
(\mathbf s_2, t_1),\ 
\ldots,\ 
\ldots,\ 
(\mathbf s_m, t_n)
\big\}\,.$$

\noindent
The log-likelihood for $\boldsymbol \theta = (\theta_0, \theta_1, \theta_2, \theta_3)\T = (\mu, \alpha, \kappa, \sigma^2)\T$ has a standard form:
$$\ell(\mathbf x, \boldsymbol\theta) = -\frac{1}{2} \log|\Gamma(\boldsymbol\theta)| - \frac{1}{2} (\mathbf{x-\mu\boldsymbol 1})\T \Gamma\inv(\boldsymbol\theta) (\mathbf{x-\mu\boldsymbol 1}) + c$$

\noindent
The derivatives with respect to the parameters are
\begin{align*}
    \frac{\partial \ell(\mathbf x,\boldsymbol\theta)}{\partial \mu} &=
    (\mathbf{x-\mu\boldsymbol 1})\T \Gamma\inv \boldsymbol 1 \\
    \frac{\partial \ell(\mathbf x,\boldsymbol\theta)}{\partial \theta_i} &= -\frac{1}{2}\mathrm{tr}\left(\Gamma\inv \frac{\partial \Gamma}{\partial \theta_i}\right) +\frac{1}{2} (\mathbf{x-\mu\boldsymbol 1})\T \left(\Gamma\inv \frac{\partial \Gamma}{\partial \theta_i} \Gamma\inv\right)(\mathbf{x-\mu\boldsymbol 1}),\ i=1,2,3\\
    \frac{\partial^2 \ell(\mathbf x,\boldsymbol\theta)}{\partial \mu^2} &= -\boldsymbol 1\T \Gamma\inv \boldsymbol 1\\ 
    \frac{\partial^2 \ell(\mathbf x,\boldsymbol\theta)}{\partial \mu\partial \theta_i} &= 
    (\mathbf{x-\mu\boldsymbol 1})\T \left(\Gamma\inv \frac{\partial \Gamma}{\partial \theta_i} \Gamma\inv\right)\boldsymbol 1,\ i=1,2,3\\
    \frac{\partial^2 \ell(\mathbf x,\boldsymbol\theta)}{\partial \theta_i\partial \theta_j} &= -\frac{1}{2}\mathrm{tr}\left(-\Gamma\inv \frac{\partial \Gamma}{\partial \theta_i}\Gamma\inv \frac{\partial \Gamma}{\partial \theta_j} + \Gamma\inv  \frac{\partial^2 \Gamma}{\partial \theta_i\partial \theta_j} \right)\\    
    &\qquad+\frac{1}{2} (\mathbf{x-\mu\boldsymbol 1})\T \left(-2\Gamma\inv \frac{\partial \Gamma}{\partial \theta_i}\Gamma\inv \frac{\partial \Gamma}{\partial \theta_j}\Gamma\inv+\Gamma\inv\frac{\partial^2 \Gamma}{\partial \theta_i\partial \theta_j}\Gamma\inv \right)(\mathbf{x-\mu\boldsymbol 1}),\ i,j=1,2,3\,.
\end{align*}
which enables us to calculate the entries $\mathcal{I}_{i,j}=-\Exp_{\mathbf X}\left[ \frac{\partial^2 \ell(\mathbf X, \boldsymbol\theta)}{\partial \theta_i\partial \theta_j} \right],\ i,j=0,1,2,3,$ of the Fisher information matrix:
\begin{align*} 
\mathcal{I}_{0,0}&= \boldsymbol 1\T \Gamma\inv \boldsymbol 1, \\
\mathcal{I}_{0,i}&=\mathcal{I}_{i,0}=0,\ i=1,2,3\\
\mathcal{I}_{i,j}&= \frac{1}{2}\mathrm{tr}\left(-\Gamma\inv \frac{\partial \Gamma}{\partial \theta_i}\Gamma\inv \frac{\partial \Gamma}{\partial \theta_j} + \Gamma\inv  \frac{\partial^2 \Gamma}{\partial \theta_i\partial \theta_j} \right)  +\frac{1}{2} \mathrm{tr} \left(2\Gamma\inv \frac{\partial \Gamma}{\partial \theta_i}\Gamma\inv \frac{\partial \Gamma}{\partial \theta_j}-\Gamma\inv\frac{\partial^2 \Gamma}{\partial \theta_i\partial \theta_j} \right)\\
&=\frac{1}{2} \mathrm{tr} \left(\Gamma\inv \frac{\partial \Gamma}{\partial \theta_i}\Gamma\inv \frac{\partial \Gamma}{\partial \theta_j}\right),\ i,j=1,2,3.
\end{align*}

\noindent
This yields a homogeneous D-type optimality criterion
\begin{align}
\Phi_D (\mathbf s, \mathbf t)&=\mathrm{det} ( \mathcal{I})^{1/4}\label{eq:D-optimal-crit-for-Gneiting}\\
\nonumber
\end{align}
which is to be maximised.

\end{document}